%% file: main.tex
\documentclass[submission,copyright,creativecommons]{eptcs}
\input{macros-maryline}
\providecommand{\event}{EXPRESS/SOS 2026}

\usepackage{iftex}

\ifpdf
  \usepackage{underscore}         
  \usepackage[T1]{fontenc}        
\else
  \usepackage{breakurl}           
  \fi

\title{The \maypreorder for Timed Systems with Asynchronous Communication}

\author{%
  Giovanni Bernardi \qquad\qquad Maryline Zhang
  \institute{Université Paris Cité, CNRS, IRIF, F-75013 Paris, France}
  \\[1ex]
  Pedro Ribeiro
  \institute{Department of Computer Science, University of York, York, YO10 5GH, UK}
}
\def\titlerunning{The \maypreorder for Timed Systems with Asynchronous Communication}
\def\authorrunning{G. Bernardi, M. Zhang, P. Ribeiro}

\begin{document}
\maketitle

\begin{abstract}
  In operational semantics after having defined how programs compute,
  one usually defines suitable preorders (or equivalences) to reason
  on programs.
  When reasoning on concurrent programs, typical refinements are
  Hennessy and De Nicola \maypreorder and \mustpreorder.

  The theory of \mustpreorder recently underwent a
  constructive overhaul which, thanks to an axiomatic approach,
  showed that the {\em standard} results for synchronous communication
  hold also for asynchronous communication, and in fact
  the synchronous theory is a special case of the asynchronous
  one. 
  These results, though, pertain to a semantic model that does not account
  for time. Since timeouts are crucial
  to program distributed systems, not accounting for time is a
  serious limitation, which calls for an axiomatic study
  of testing preorders for (models of) systems with both time
  and communication via some shared medium (\ie asynchronous communication).

  This paper is a first step in this axiomatic study.
  Technically, to reason on time we first enrich the framework
  presented in recent works by Bernardi et al.,
  and then we show that the \maypreorder
  coincides with inclusion of weak timed traces.
  We also show that this is {\em not} the case in a stronger
  model where we assume a typical property called {\em maximal progress}.
  This problem is independent from asynchronous communication,
  and it suggests that the standard techniques of testing theory
  do not work in a number of timed settings.
  In turn, this calls for a deeper study of this theory.
\end{abstract}

\renewcommand{\mp}{\axiom{maximal-progress}}

\begingroup
\renewcommand{\STS}{\TSTS}
\renewcommand{\Actfin}{\mathcal{W}}
\renewcommand{\trSym}{\ttrSym}
\renewcommand{\obaFB}{\obaTFB}
\renewcommand{\obaFW}{\obaTFW}
\renewcommand{\testtraceSym}{\testttSym}
\newcommand{\Labels}{L}
\newcommand{\ActR}{\actR}
\renewcommand{\testconvSym}{\ttestconvSym}
\renewcommand{\testaccSym}{\ttestaccSym}

\newcommand{\axcmpl}{\textsc{AxCmpl}}

\input introduction

\input preliminaries
\input sanity-check-wt

\input result
\input appendix-prop-tests
\input maximal-progress
\input rw
\input conclusion

\bibliographystyle{eptcs}%
\bibliography{may.bib}%

\endgroup
\end{document}

%% file: macros-maryline.tex
\usepackage{amsthm}
\newtheorem{definition}{Definition}

\newtheorem{lemma}{Lemma}

\newtheorem{example}{Example}
\input{macros}
\usepackage{cleveref}
\tikzcdset{diagrams={sep=scriptsize}}
\usepackage[shortlabels]{enumitem}
\setlist{itemsep=0pt,parsep=0pt}
\setlist[description]{font=\normalfont\scshape}
\usepackage{thm-restate}
\newlist{tablist}{enumerate}{1}
\crefname{tablisti}{table}{tables}
\newlist{corlist}{enumerate}{1}
\crefname{corlisti}{corollary}{corollaries}
\setlist[corlist]{label=\arabic*.,ref=\thecorollary.\arabic*}
\newlist{lemlist}{enumerate}{1}
\crefname{lemlisti}{lemma}{lemmas}
\setlist[lemlist]{label=\arabic*., ref=\thelemma.\arabic*}
\usepackage{mathpartir}

\newcommand{\liff}{\text{ iff }}

\renewcommand{\land}{\text{ and }}
\newcommand{\lsuchthat}{\text{ such that }}

\renewcommand{\thereexists}{\text{there exists }}

\newcommand{\Namesf}{\Names^\star}

\renewcommand{\stauserver}{\rname{Proc}\xspace}
\renewcommand{\stauclient}{\rname{Test}\xspace}
\renewcommand{\scom}{\rname{Com}\xspace}
\newcommand{\sdelay}{\rname{Delay}\xspace}
\newcommand{\sdelayMP}{\rname{Delay-MP}\xspace}

\renewcommand{\boom}{\axiom{Input-Boomerang}}

\renewcommand{\st}[1][]{\ensuremath{\mathrel{\overset{#1}\longrightarrow}}}

\DeclareMathOperator{\opMayF}{\textsc{mayf}}
\newcommand{\opBad}{\textsc{bad}}
\newcommand{\testtraceSym}{\ensuremath{t}}
\newcommand{\testttSym}{\ensuremath{tt}}

\newcommand{\maypreorder}{$\opMay$-preorder\xspace} 
\newcommand{\badSym}{\opBad\xspace}
\renewcommand{\goodSym}{\textsc{good}\xspace}

\renewcommand{\bad}[1]{\opBad(#1)}

\newcommand{\MayF}[2]{{\ensuremath{#1 \mathrel{\opMayF} #2}}}
\newcommand{\MayFn}[3]{{\ensuremath{#1 \mathrel{\opMayF_{#3}} #2}}}
\newcommand{\MayFmp}[2]{{\ensuremath{#1 \mathrel{\opMayF^\textsf{mp}} #2}}}
\newcommand{\Nmayfmp}[2]{{\ensuremath{#1 \centernot{\opMayF^\textsf{mp}} #2}}}

\newcommand{\trSym}{tr}
\newcommand{\ttrSym}{ttr}

\newcommand{\testtrace}[1]{\testtraceSym(#1)}

\newcommand{\timedeterminacy}{\axiom{Time-determinacy}}
\newcommand{\zerodelay}{\axiom{Zero-delay}}
\newcommand{\timeadditivity}{\axiom{Time-additivity}}

\newcommand{\OCM}{\axiom{OCM}}
\newcommand{\FB}{\axiom{FB}}
\newcommand{\OD}{\axiom{OD}}
\newcommand{\OT}{\axiom{OT}}
\newcommand{\OCF}{\axiom{OCF}}
\newcommand{\BOD}{\axiom{BOD}}
\newcommand{\IB}{\axiom{IB}}
\newcommand{\FFB}{\axiom{FFB}}

\renewcommand{\obaFB}{\textsc{Fdb}\xspace}
\renewcommand{\obaFW}{\textsc{Fwd}\xspace}
\newcommand{\obaTFB}{\textsc{TFdb}\xspace}
\newcommand{\obaTFW}{\textsc{TFwd}\xspace}

\newcommand{\Rg}{\ensuremath{\mathbb{R}_{>0}}}
\newcommand{\Rge}{\ensuremath{\mathbb{R}_{\geq 0}}}
\newcommand{\traceSet}{\ensuremath{(\Act \cup \Rg)^\star}}

\newcommand{\actR}{\ensuremath{(\mathsf{Act} \cup \Rg)}}

\newcommand{\wtreflR}{\rname{wt-refl}}
\newcommand{\wttauR}{\rname{wt-tau}}
\newcommand{\wtmuR}{\rname{wt-mu}}
\newcommand{\wttimeR}{\rname{wt-time}}

\renewcommand{\wtrefl}{\wtreflR\xspace}
\renewcommand{\wttau}{\wttauR\xspace}
\renewcommand{\wtmu}{\wtmuR\xspace}
\newcommand{\wttime}{\wttimeR\xspace}

\newcommand{\card}[1]{\lvert #1 \rvert}
\newcommand{\timeAx}{\axiom{TimeAx}}
\newcommand{\fdbAx}{\axiom{FdbAx}}
\newcommand{\fwdAx}{\axiom{FwdAx}}
\newcommand{\LTS}{LTS\xspace}
\newcommand{\TLTS}{TLTS\xspace}
\newcommand{\STS}{STS\xspace}
\newcommand{\TSTS}{TSTS\xspace}
\newcommand{\delay}{\ensuremath{d}}
\newcommand{\setS}{\ensuremath{\mathcal{W}}}
\newcommand{\traceSetAct}{\ensuremath{\setS \setminus (\Rg \cdot \setS)}}

\newcommand{\cnvepsilonR}{\rname{cnv-epsilon}}
\newcommand{\cnvmuR}{\rname{cnv-mu}}

\renewcommand{\cnvepsilon}{\cnvepsilonR\xspace}
\renewcommand{\cnvmu}{\cnvmuR\xspace}

\renewcommand{\opMusti}{\opMust\ensuremath{_i^t}}
\renewcommand{\opMustset}{\opMust_{\textsf{set}}^t}

\newcommand{\ttestconvSym}{\mathit{ttc}} 
\newcommand{\ttestaccSym}{\mathit{tta}} 

\newcommand{\wtaceto}[1]{\ensuremath{\mathrel{\overset{#1}{\Longrightarrow}_{\textsc{ails}}}}}

\usepackage{tcolorbox}
\tcbuselibrary{breakable}
\tcbuselibrary{skins}
\newtcolorbox{expbox}{%
  colback=yellow!40,colframe=yellow!60,breakable,skin=bicolor}
\newtcolorbox{argbox}{%
  colback=teal!25,colframe=teal!50,breakable,skin=bicolor}
\newtcolorbox{todobox}{%
  colback=red!25,colframe=red!50,breakable,skin=bicolor}
\newtcolorbox{herebox}{%
  colback=orange!25,colframe=orange!50,breakable,skin=bicolor}


%% file: introduction.tex
\section{Introduction}
\label{sec:intro}

To reason on a programming language via operational semantics,
the first step is to define how programs compute, and the second
is to define a preorder (or equivalence) to reason on programs
in a compositional manner~\cite{DBLP:books/ws/AmadioB27}.
Defining preorders on programs is necessary also to have
a proof technique for
\begin{inparaenum}[(i)]
  \item correct software updates, that is
  to show that version~2 of a software can replace version~1
  without causing any regression;
  \item iterative development, which, given a specification,
  lets us arrive at a correct by construction implementation
  by refining the specification in a step-wise manner.
\end{inparaenum}

One of the earliest such preorders was proposed
in Morris' PhD thesis~\cite{morrisphd} to reason on
deterministic higher-order programs, \ie the $\lambda$-calculus.
To reason on first-order {\em non-deterministic} programs,
as we do in concurrency theory, two standard preorders
are the so called \mustpreorder and \maypreorder by De Nicola and
Hennessy~\cite{DBLP:conf/programm/Hennessy82,DBLP:journals/tcs/NicolaH84,DBLP:books/daglib/0066919}.
Both are defined contextually, %
that is by letting $\serverA \leq \serverB$ whenever for every test~$\client$
if the parallel composition~$\csys{\serverA}{\client}$
enjoys some property, \ie $\phi(\csys{\serverA}{\client})$,
then so does~$\csys{\serverB}{\client}$, \ie $\phi(\csys{\serverB}{\client})$.
The property~$\phi$ is typically some ``observable'' like termination,
an error, a barb, etc~\ldots .

The \mustpreorder is formulated in a ``positive'' manner:
one writes $\serverA \mustleq \serverB$ whenever
for {\em every} test~$\client$,
if~$\serverA$ passes~$\client$ in {\em every} computation,
then also~$\serverB$ passes~$\client$ in {\em every} computation.
This preorder preserves test satisfaction, \ie something {\em good},
and thus, at least intuitively, it preserves a liveness property
(``something good must happen'').

In contrast, following~\cite{DBLP:conf/esop/KoutavasH11},
we present the \maypreorder in a ``negative'' manner:
first, we write $\mayf{\serverA}{\client}$ (read $\serverA$ may fail the test $\client$)
whenever in {\em some} computation of~$\csys{\serverA}{\client}$
the test fails, \ie it reaches a {\em bad} state.
The reader familiar with unit testing or the use of assertions
may recognise that $\mayf{\serverA}{\client}$ means that
there exists an execution of $\csys{\serverA}{\client}$
in which some assertion in the test~$\client$ is not satisfied,
thereby raising some exception/error (\ie ``something bad happens'').
Secondly, we write $\serverA \mayfleq \serverB$ whenever
for every test~$\client$,
$\mayf{\serverA}{\client}$ implies that
$\mayf{\serverB}{\client}$.
This preorder is useful to ensure software safety, \ie
that nothing bad happens. The workflow is as follows:
to being with, fix a  {\em specification} $\serverB$,
and then, given an implementation $\serverA$,
to ensure that it is correct \wrt~$\serverB$,
it suffices to prove that $\serverA \mayfleq \serverB$.
If this is the case, then by definition all
tests passed (\ie not failed) by the specification~$\serverB$
are passed (\ie not failed) also by the implementation~$\serverA$,
and thus nothing bad can happen by replacing
the specification~$\serverB$ with the implementation~$\serverA$~\cite{DBLP:conf/ifipTCS/Glabbeek10}.

The effective use of testing preorders is hampered by the universal
quantification on tests employed in their definitions. %
The first problem we face working with testing theory
(and contextual relations in general)
is therefore {\em the definition} of an alternative preorder~$\altleq$ such that
\begin{enumerate}[(i)]
  \item the definition gives a proof method that
        does away with the universal quantification on tests;
  \item\label{pt:adequate} the preorder~$\altleq$ is {\em sound}
        wrt the contextual preorder, \ie ${\altleq} \subseteq {\mayfleq}$,
  \item\label{pt:fully-adequate} and also complete, \ie ${\mayfleq} \subseteq {\altleq}$.
\end{enumerate}
An alternative terminology for \ref{pt:adequate} and \ref{pt:fully-adequate}
is that~$\altleq$ is {\em adequate} and {\em fully-adequate} \wrt $\mayfleq$~\cite{DBLP:books/ws/AmadioB27}.

Bernardi et al. have proven in~\cite{DBLP:conf/esop/BernardiCLS25,toplas} that the three {\em standard} alternative preorders for~$\mustleq$
are fully-adequate also in presence of communication via a shared medium
(\ie asynchronous communication).
Two of these standard preorders are based respectively on comparing
acceptance sets~\cite{DBLP:books/daglib/0066919}, and
must-sets~\cite{DBLP:journals/tcs/NicolaH84}, while the third is
the failure-divergence refinement~\cite{DBLP:journals/iandc/KanellakisS90,DBLP:journals/jacm/BrookesHR84,550448}.
The result of~\cite{bernardi:hal-05602369} is in fact stronger: it states
that the proofs of full-adequacy in case of synchronous communication
are merely a special case of the ones for asynchronous communication.
This suggests that in studying testing preorders the standard
definitions should be used as much as possible, possibly amending
the \LTS of programs, for instance, for asynchrony it suffices to
use Honda and Tokoro forwarding \cite{DBLP:conf/ecoop/HondaT91}.
In this paper we follow this approach.

One key step in our technical development is the use
of axioms over \LTSs à la Selinger~\cite{DBLP:conf/concur/Selinger97}:
instead of fixing any particular calculus we model the behaviours of
  {\em both} programs and the shared communication medium used to
exchange messages via two sets of axioms on \LTSs~\cite{toplas,bernardi:hal-05602369}, namely \fdbAx and \fwdAx, that we present in \Cref{fig:axioms} and \Cref{fig:axioms-forwarders}.
As we will see, the axioms \fdbAx described the behaviours of programs,
and are modelled \eg by the early style \LTSs of calculi like asynchronous
\CCS with value passing (\VACCS); the axioms \fwdAx instead describe the
behaviours of programs together with a communication medium, and
are modelled \eg by the \LTS of \VACCS enhanced with forwarding à la
Honda and Tokoro~\cite{DBLP:conf/ecoop/HondaT91}.

In this paper we combine the axioms \fdbAx and \fwdAx
of~\cite{toplas,bernardi:hal-05602369}
with the axioms \timeAx given in \Cref{fig:time-axioms}.
They are standard axioms to model the passage of time, discussed for instance
in~\cite[Section 9.2]{reactive-systems}, and ensure that in the formal model
the passage of time is deterministic, can always be split in smaller delays,
and that every process can let~$0$ time units pass.
We thus work in a setting where
\begin{enumerate}[(a)]
  \item processes are states in timed labelled transition systems, and
  \item communication between programs and tests takes place by
        storing messages in a shared communication medium, thereby being asynchronous,
\end{enumerate}
and we show that the standard alternative characterisation
of the \maypreorder\ holds (\Cref{th:t-alt-charac-may-fwd}):
\begin{equation}
  \label{eq:main-result}
  \forall \serverA, \serverB \models \fwdAx \wedge \timeAx
  . \,
  \serverA \mayfleq \serverB \text{ iff }  \serverA \traceleq \serverB
\end{equation}
where~$\traceleq$ denotes the inclusion of timed weak traces.
Since the impact of the combination of the two families of axioms
(respectively for asynchronous communication and for time passage)
on standard results and proof techniques is a priori not clear,
\Cref{eq:main-result} sheds light on the matter.
Note that using \fwdAx in \Cref{eq:main-result} seems necessary,
because the standard technique (\ie trace inclusion)
does not work for the models of \fdbAx, for instance in asynchronous \CCS
we have $a.\co{a} \mayfleq \Nil$, and $a.\co{a} \wt{a} \co{a}$
while $\Nil \Nwt{a}$. This is coherent with the results of \cite{DBLP:conf/fsttcs/CastellaniH98,toplas,bernardi:hal-05602369}.

A priori \Cref{eq:main-result} suggests that axioms for asynchronous
communication and axioms for time can be combined without breaking
standard techniques. In reality the situation is more subtle.
Consider the following \mp axiom:
\begin{equation}
  \label{eq:maximal-progress}
  \forall p. p \st[\tau] \implies \forall d \in \Rg. \lnot (p \st[\delay]).
\end{equation}
where as usual $  p \st[\tau]  $ represents a step of computation,
and $ p \st[\delay] $ means that~$p$ can let~$d$ units of time pass.
This axiom establishes a connection between passage of time and
computation: as long as a process~$p$ can perform some calculation,
it cannot let time pass.

Since the standard semantics of parallel composition does not enjoy
\mp, adding it to the axioms requires
defining a parallel composition~$\csysmp{-}{-}$,
whose semantics satisfies the axiom, and then adapting
\maypreorder by defining a novel preorder~$\mayfleqmp$.
It turns out that 
a key technical property (\Cref{lem:zipping}) does not hold for $\csysmp{-}{-}$,
nor does the standard characterisation of the \maypreorder:

\begin{equation}
  \label{eq:trace-inclusion-not-sound}
  \exists \serverA, \serverB \models \timeAx \wedge \mp
  . \,
  \serverA \traceleq \serverB
  \text{ and }
  \lnot(\serverA \mayfleqmp \serverB).
\end{equation}
that is, trace inclusion is not sound \wrt\ the \maypreorder if the
scheduler guarantees the \mp property.
This is surprising, because a priori adding axioms may reduce
the expressivity of tests, thereby breaking the
completeness result, not the soundness one
(the empty set is trivially sound \wrt the preorder~$\mayfleq$).
Indeed, we will see that the root cause of the problem is
the necessary change in the semantics of parallel composition
(\ie the switch from $\csys{-}{-}$ to the operator $\csysmp{-}{-}$ in the definitions).
In passing, note that this lets us present
a counterexample to \cite[Theorem 1]{testingtimedCCS}.

\medskip

{\bfseries Contributions: }
Technically, the result of this paper is \Cref{eq:main-result}.
Owing to our axiomatic approach,
to prove it in \Cref{tab:prop-tt} we define a set of axioms sufficient
for the completeness argument to go through.
To the best of our knowledge both \Cref{eq:main-result}
and our set of axioms is novel.
Scientifically, though, the troubles caused by~\mp,
and in particular \Cref{eq:trace-inclusion-not-sound},
are the main contribution of this submission.
\Cref{ex:traceleq-not-sound}
explains why
\Cref{eq:trace-inclusion-not-sound} holds,
and shows thereby that that the study
of testing theory in a timed setting warrants particular care,
especially the study of the \mustpreorder,
because its definition relies implicitly on an assumption of \mp.

\medskip

{\bfseries Paper structure: }
In \Cref{sec:background} we present the axioms of the semantic model, %
we explain the most important ones, and we recall the semantics of parallel
composition.
In \Cref{sec:weak-transitions} we define and study the notion
of weak timed traces that our result relies on, and we lay bare
the relation between these traces and parallel composition
(Lemmas \ref{lem:zipping} and \ref{lem:unzipping}).
In \Cref{sec:result} we define the  \maypreorder, and then state and
prove our main result (\Cref{th:t-alt-charac-may-fwd}).
We present the axioms for the proof of completeness in \Cref{tab:prop-tt}.
We devote \Cref{sec:mp} to the difficulties caused by the maximal progress axiom.
In \Cref{sec:rw} we touch on related work, and we conclude this paper in
\Cref{sec:conclusion}.

%% file: preliminaries.tex
\begin{figure}[t]
  \hrulefill\\
  \centering
  \begin{tabular}{c@{\hskip 30pt}c@{\hskip 30pt}c}
    \begin{tikzcd}
      \state \arrow[r, "\delay"] \arrow[d, "\delay"]
      & \state' \\
      \state''
    \end{tikzcd}
    $\Rightarrow \state' = \state''$
                     &
    \begin{tikzcd}
      \state \arrow[loop right, "0"]
    \end{tikzcd}
                     &
    \begin{tikzcd}
      \state \arrow[r, "\delay+\delay'"]
      & \state'
    \end{tikzcd}
    $\Rightarrow$
    \begin{tikzcd}
      \state \arrow[r, "\delay+\delay'"] \arrow[d, "\delay"]
      & \state'
      \\
      \state'' \arrow[ru, "\delay'" below right ]
    \end{tikzcd}
    \\
    \timedeterminacy & \zerodelay & \timeadditivity
  \end{tabular}
  \caption{Time axioms.}
  \label{fig:time-axioms}
  \hrulefill
\end{figure}
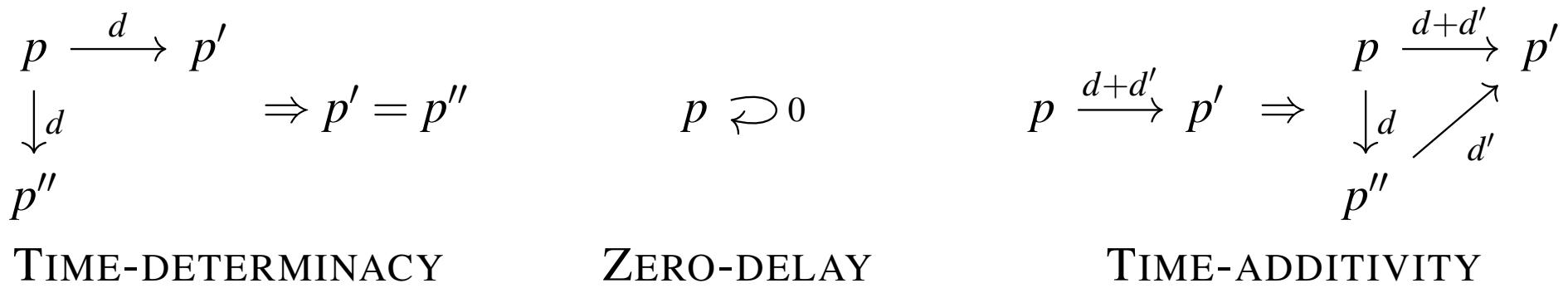

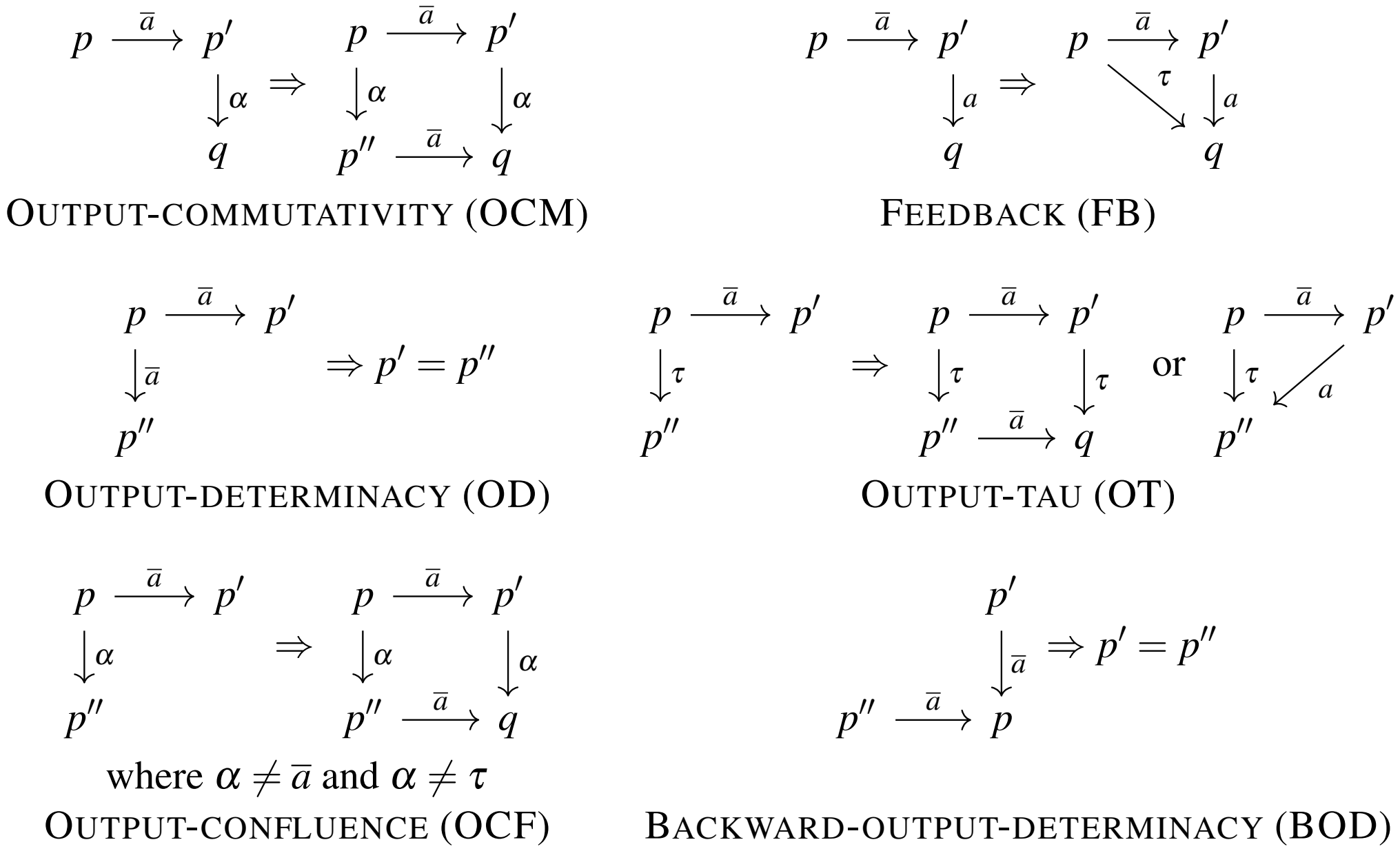
\begin{figure}[t]
  \hrulefill\\
  \centering
  \begin{tabular}{c@{\hskip 9pt}c}
    \begin{tikzcd}
      \state \arrow[r, "\co{\aa}"]
      & \state' \arrow[d, "\alpha"] \\
      & \stateB
    \end{tikzcd}
    $\Rightarrow$
    \begin{tikzcd}
      \state \arrow[r, "\co{\aa}"] \arrow[d, "\alpha"]
      & \state' \arrow[d, "\alpha"] \\
      \state'' \arrow[r, "\co{\aa}"]
      & \stateB
    \end{tikzcd}
                               &
    \begin{tikzcd}
      \state \arrow[r, "\co{\aa}"]
      & \state' \arrow[d, "\aa"] \\
      & \stateB
    \end{tikzcd}
    $\Rightarrow$
    \begin{tikzcd}
      \state \arrow[r, "\co{\aa}"] \arrow[rd, "\tau"]
      & \state' \arrow[d, "\aa"] \\
      & \stateB
    \end{tikzcd}
    \\
    \outputcommutativity(\OCM) & \outputfeedback(\FB)
    \\[10pt]
    \begin{tikzcd}
      \state \arrow[r, "\co{\aa}"] \arrow[d, "\co{\aa}"]
      & \state' \\
      \state''
    \end{tikzcd}
    $\Rightarrow \state' = \state''$
                               &
    \begin{tikzcd}
      \state \arrow[r, "\co{\aa}"] \arrow[d, "\tau"]
      & \state' \\
      \state''
    \end{tikzcd}
    $\Rightarrow$
    \begin{tikzcd}
      \state \arrow[r, "\co{\aa}"] \arrow[d, "\tau"]
      & \state' \arrow[d, "\tau"] \\
      \state'' \arrow[r, "\co{\aa}"]
      & \stateB
    \end{tikzcd}
    \,\, or
    \begin{tikzcd}
      \state \arrow[r, "\co{\aa}"] \arrow[d, "\tau"]
      & \state' \arrow[ld, "\aa"] \\
      \state''
    \end{tikzcd}
    \\
    \outputdeterminacy(\OD)    & \outputtau(\OT)
    \\[10pt]
    \begin{tikzcd}
      \state \arrow[r, "\co{\aa}"] \arrow[d, "\alpha"]
      & \state' \\
      \state''
    \end{tikzcd}
    $\Rightarrow$
    \begin{tikzcd}
      \state \arrow[r, "\co{\aa}"] \arrow[d, "\alpha"]
      & \state' \arrow[d, "\alpha"] \\
      \state'' \arrow[r, "\co{\aa}"]
      & \stateB
    \end{tikzcd}
                               &
    \begin{tikzcd}
      & \state' \arrow[d, "\co{\aa}"] \\
      \state'' \arrow[r, "\co{\aa}"]
      & \state
    \end{tikzcd}
    $\Rightarrow \state' = \state''$
    \\
    where $\alpha \neq \co{\aa}$ and $\alpha \neq \tau$
    \\
    \outputconfluence(\OCF)    & \outputdeterminacyinv(\BOD)
  \end{tabular}
  \caption{Axioms for asynchrony.}
  \label{fig:axioms}
  \hrulefill
\end{figure}

\begin{figure}[t]
  \hrulefill\\
  \centering
  \begin{tabular}{cc}
    \begin{tikzpicture}
      \node (p) {$\state$};
      \node[right=+40pt of p] (p') {$\state'$};
      \path[->]
      (p) edge [bend left] node[above] {$\aa$} (p')
      (p') edge [bend left] node[above] {$\co{\aa}$} (p);
    \end{tikzpicture}
               &
    \begin{tabular}{l@{\hskip 4pt}c@{\hskip 0pt}l}
      \begin{tikzcd}
        \state \arrow[r, "\co{\aa}"]
        & \state' \arrow[d, "\aa"] \\
        & \stateB
      \end{tikzcd}
       & $\Rightarrow$
       & \,\, $\state \st[\tau] \stateB$ or $\state = \stateB$
    \end{tabular}
    \\[5pt]
    \boom(\IB) & \fwdfeedback(\FFB)
  \end{tabular}
  \caption{Axioms replacing \outputfeedback axiom for output-buffered agents
    with forwarding.}
  \label{fig:axioms-forwarders}
  \hrulefill
\end{figure}
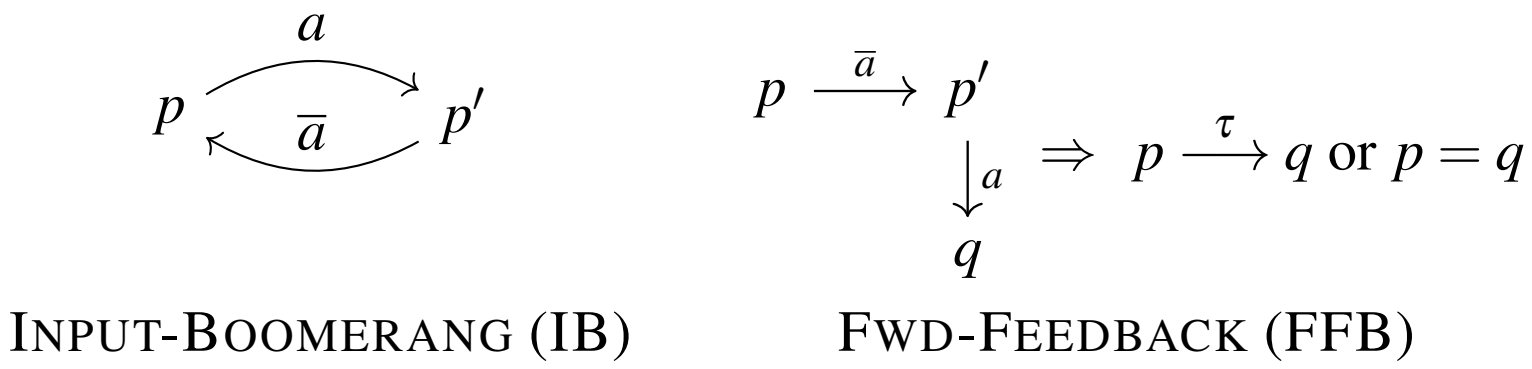

\section{Axioms and parallel composition}
\label{sec:background}

We introduce the semantic model in which we work.
We assume a countable set of names~$\Names$, ranged over by $a,b,c,\ldots$,
and an analogous set of co-names,~$\co{\Names}$, ranged over by
$\co{a},\co{b},\co{c},\ldots$.
We further let
$\Act = \Names \cup \co{\Names}$,
$\Acttau = \Act \cup \set{\tau}$, and
$\Labels = \Acttau \cup \Rge$.
We refer to $L$ as the set of {\em labels}.
We let %
$\mu$ range over $\Act$,
$\alpha$ range over $L$,
$\delay$ over $\Rge$,
and $\lambda$ over $\actR$.
We assume an involutive bijection $\co{ \cdot } : \actR \rightarrow \actR$ where
$\co{\delay} = \delay$.

In order to define transitions systems we rely on the three sets
of axioms that are depicted in \Cref{fig:time-axioms},
\Cref{fig:axioms}, and \Cref{fig:axioms-forwarders}.
For brevity the quantifications are omitted, assuming
by convention that the quantifiers on the left-hand side of
each axiom are universal, while on the right-hand side
are existential. The only exception is axiom \boom,
where the quantification is $ \forall p \forall a \exists p' $.
Let \timeAx denote the conjunction of the axioms in \Cref{fig:time-axioms}.
They are standard~\cite{reactive-systems} so we do not discuss them.

\begin{definition}[TLTS]
  A timed labelled transitions system (\TLTS) is a triple
  $\genlts = \lts{\States}{\Labels}{\st}$,
  where~$\States$ is a set of states,~$\Labels$ is the set of labels defined above,
  and~${\st} \subseteq \States \times \Labels \times \States$ is a labelled transition relation that satisfies the axioms \timeAx
  (\ie $\genlts \models \timeAx$).
\end{definition}
\noindent When convenient, we use the subscript notation~$\genlts_X$
to say that a given \TLTS $\genlts$ has set of states~$X$ .

We now move to the axioms for asynchronous input/outputs that
are given in \Cref{fig:axioms} and whose conjunction we denote
\fdbAx. They are Selinger axioms for output-buffered agents with
feedback~\cite{DBLP:conf/concur/Selinger97} plus \outputdeterminacyinv.
Since they are amply discussed in~\cite{DBLP:conf/esop/BernardiCLS25,toplas},
here we comment just on \outputcommutativity and \outputtau.
The \outputcommutativity axiom ensures that processes can perform
only outputs that are always ``in parallel'' with the actual control
part of the process. This is akin to stating that any output message
must be contained in a memory external to the actual code.
Note that this is typical of standard imperative languages where the control
(\ie the program) modifies a state according to some reduction semantics~\cite{DBLP:conf/mfcs/HennessyP79,DBLP:journals/iandc/Brookes96,PPA,rival:hal-02402597,DBLP:books/ws/AmadioB27}.
The \outputtau states that whenever a process performs a $\tau$-transition
it can be because either
\begin{enumerate}[(1)]
  \item it performs some internal computations (the unfolding of a loop, and the choice of branch in a conditional, \ldots); or
  \item it performs a side-effect, \ie thanks to an input it consumes a message
        that is in the memory.
\end{enumerate}
Note that in \Cref{fig:axioms} and \Cref{fig:axioms-forwarders} the labels
pertain just to (co-)names. If a set of values is defined, it is obvious how to generalise
the axioms to labels carrying values, \ie $a?u, a!u$ or $(a,u), \co{(a,u)}$.

The axioms in \Cref{fig:axioms} are powerful enough to capture the semantics of calculi
like asynchronous \CCS with value passing (\VACCS).
First of all, since in asynchronous
calculi outputs have no continuation and can be written only in parallel,
we have the following fact.
\begin{lemma}
  \label{lem:output-shape}
  For every $\server \in \VACCS$ there exists
  a $p' \in \VACCS$
  and a possibly empty multiset of outputs
  $\mset{ a_1!u_1, \ldots, a_n!u_n}$ such that
  \begin{enumerate}[(a)]
    \item
          $\server \equiv \server' \mid a_1!u_1 \mid \ldots \mid a_n!u_n$, and
    \item $\server' \st[\alpha]$ implies $\alpha$ is not an output.
  \end{enumerate}
\end{lemma}
\noindent
Machine checked proofs of this lemma can be found in~\cite[Lemma 2.17]{toplas}
for asynchronous \CCS, in~\cite[Lemma 30]{bernardi:hal-05602369} for \VACCS,
and a pen-and-paper version for asynchronous $\pi$-calculus is outlined in~\cite[Lemma 5.3.1]{DBLP:books/daglib/0004377}.

A consequence of \Cref{lem:output-shape} is the property we announced.
\begin{lemma}
  The early style \LTS of \VACCS modulo structural equivalence is a model
  of the axioms \fdbAx.
\end{lemma}
\noindent
This lemma is proven in~\cite[Lemma 34]{bernardi:hal-05602369},
via an argument similar to the proof for asynchronous \CCS presented in~\cite[Lemma 2.18]{toplas}.

The reason why the early style \LTS of \VACCS enjoys \outputcommutativity
is \Cref{lem:output-shape}, which suggests that the axioms \fdbAx capture
the behaviour of a program (the control) together with some sort of
``container'' for the data. In the statement of the lemma this ``container'' is
the multiset of outputs.
Notice that the ``container'' does not really model a memory, because
one crucial feature is missing: a memory (\ie communication medium) is {\em input-enabled}.
To start with, in real life anybody can put a letter in a mailbox,
\ie physical mailboxes are input-enabled.
The reader familiar with IO-automata~\cite{10.1145/3788687}
will not be surprised by requiring the communication medium to be input-enabled, %
neither will be the reader familiar with concurrent objects~\cite{DBLP:journals/tcs/JeffreyR05}
or with the forwarding proposed by Honda and Tokoro~\cite{DBLP:conf/ecoop/HondaT91}.
Forwarding is a technique used by the $\pi$-calculus community to reason
on (variants of) the asynchronous \CCS and $\pi$-calculus~\cite{DBLP:conf/ecoop/HondaT91,DBLP:books/daglib/0018113,DBLP:conf/esop/BernardiCLS25,bernardi:hal-05602369}, and it is exactly
what adds the input-enabledness to the syntactic terms of calculi,
thereby producing an \LTS that satisfies \boom.
The details can be found in~\cite[Lemma 2]{DBLP:conf/esop/BernardiCLS25}.

We axiomatise the behaviour of a program together
with an input-enabled memory by letting \fwdAx be the
conjunction of the axioms in \Cref{fig:axioms-forwarders}
together with the ones in \Cref{fig:axioms} {\em except} \outputfeedback.
The axiom \boom guarantees that in every execution
a process can always perform any input (\ie it is input-enabled),
and if it does then it changes state (the memory is mutable).
The state that it reaches is ready to output the datum
stored in the memory by performing the input, and if
it does, the memory reverts the state preceding the input.
The \boom axiom holds for the \LTSs of multisets (add/remove),
stacks (push/pop), and the ordinary state (set/get).
Multisets are of interest to reason on distributed systems,
because they model communication via {\tt UDP},
which does not retain the message order.
Consider the following example.

\newcommand{\NBLabels}{\co{\Names}}
\newcommand{\mem}{M}

\begin{example}
  \label{ex:MO}
  We present the \LTS of an unordered mutable memory.
  Let \Val\ be a set of values, and suppose we want to reason on the
  content of a shared memory in which~$\Names$ are the memory locations
  (in our particular case, channels), and each location may contain
  a finite unordered amount of values.
  We model this memory via elements of the function space
  $$
    \MO = \Names \rightarrow (\Val \rightarrow \N)
  $$
  We let the symbols $\mem, N, \ldots$ range over~$\MO$.
  Note that the elements of~$\MO$ have the same domain
  of the usual state for imperative languages,
  \ie memory locations, with the
  difference that, to reason on  {\tt UDP}, as codomain
  we have to use multisets of values instead of a single value.
  In our setting the empty memory is the constant
  $\lambda x \lambda y. 0$.

  A handier notation to represent memory states in examples
  is the standard multiset notation, \ie $\mset{\ldots}$. For instance,
  $$
    \varnothing,
    \mset{ (a,1) },
    \mset{ (a,9), (a,9)},
    \mset{ (a,3), (b,5), (a,7), (b,5)} \in \MO
  $$
  denote respectively the memory that is empty,
  that contains $1$ in channel $a$,
  that contains two occurrences of the value $9$ in channel $a$, \ldots.
  We also denote with~$\uplus$ the multiset union.

  The way in which a multiset interacts with the environment is
  formalised by the following transition rules, for every $a \in \Names$ and $u \in \Val$:
  \begin{enumerate}[(1)]
    \item\label{pt:mo-input}
          $ M \st[ (a,u) ]_{\sf m} M \uplus \mset{ (a,u) }$; and
    \item\label{pt:mo-output}
          $ M \uplus \mset{ (a,u) } \st[ \co{(a,u)} ]_{\sf m} M$.
  \end{enumerate}
  Rule \ref{pt:mo-input} states that a memory can perform any input
  (\ie it is input-enabled), thereby changing its state by adding
  to the appropriate location the value read.
  Rule \ref{pt:mo-output} states the dual:
  a memory can output any datum that it contains, thereby removing it. %
  The \LTS $\lts{\MO}{\Act}{\st_{\sf m}}$ enjoys \boom.
  Note that this LTS does not contain $\tau$ transitions.
  This should be obvious: a communication medium (\ie the memory)
  performs no computations, because it is merely passive and
  manipulated by programs.
  The \LTS that we just defined is depicted in~\cite[Fig.~3.2]{DBLP:series/txtcs/Fokkink07}
  for a model of value passing where values are in~$\set{0,1}$ and where there is only one channel that is thus omitted from the labels.%
  \hfill\qed
\end{example}
As for forwarding, we have the following fact~\cite{DBLP:conf/ecoop/HondaT91}.
\begin{lemma}
  The early style \LTS of \VACCS modulo structural equivalence,
  once enhanced with forwarding, is a model
  of the axioms \fwdAx.
\end{lemma}
\begin{proof}
  The (mechanised) proof of this fact is given in Point (1) of~\cite[Lemma 11]{bernardi:hal-05602369}.
\end{proof}

The axioms \timeAx pertain to the transitions labelled by delays,
while \fdbAx and \fwdAx give conditions on inputs and outputs, and are
thereby orthogonal to \timeAx.

We now combine them by defining the two sets of \TLTS that we study
in the rest of the paper:
\begin{equation}
  \label{eq:families}
  \begin{array}{lll}
    \obaFB & = & \setof{\genlts}{\genlts \models \fdbAx \wedge \timeAx},
    \\
    \obaFW & = & \setof{\genlts}{\genlts \models \fwdAx \wedge \timeAx}.
  \end{array}
\end{equation}

\begin{figure}[t]
  \hrulefill\\
  \centering
  \begin{tabular}{l@{\hskip 30pt}l@{\hskip 30pt}l@{\hskip 30pt}l}
    \stauserver
     & \stauclient
     & \scom
     & \sdelay
    \\
    \inferrule
    {\server \st[\alpha] \server'}
    {\csys{\server}{\client} \st[\alpha] \csys{\server'}{\client}}
     & \inferrule
    {\client \st[\alpha] \client'}
    {\csys{\server}{\client} \st[\alpha] \csys{\server}{\client'}}
     &
    \inferrule
    {\server \st[\mu] \server'    \\ \client \st[\co{\mu}] \client'}
    {\csys{\server}{\client} \st[\tau] \csys{\server'}{\client'}}
     &
    \inferrule
    {\server \st[\delay] \server' \\ \client \st[\delay] \client'}
    {\csys{\server}{\client} \st[\delay] \csys{\server'}{\client'}}
  \end{tabular}
  \caption{The \TLTS of server-client systems.}
  \label{fig:rules-STS}
  \hrulefill
\end{figure}


Now that we have established the \TLTS that we are concerned with,
we introduce the parallel composition over them via the rules
in \Cref{fig:rules-STS}.
They are standard, and rule \sdelay ensures that physical time passes
uniformly for all the processes that run concurrently.
Even though the semantics is standard, the asymmetric notation
$\csys{\server}{\client}$ is not.
Throughout this paper we have the following two asymmetries:
\begin{inparaenum}[(i)]
  \item %
  the process~$\server$ belongs to \fwdAx, \ie its behaviour models the communication medium,
  while~$\client$ belongs to \fdbAx;
  \item %
  the process~$\server$ is the process tested by the test~$\client$.
\end{inparaenum}
To formally define the \maypreorder we focus on the transitions labelled
with $\tau$ or with a delay: given a
\TLTS $\lts{\csys{\server}{\client}}{ \set{\tau} \cup \Rge }{ \st }$,
we say that a \emph{computation} of $\csys{\server}{\client}$ is a
possibly infinite sequence of transitions that starts from $\csys{\server}{\client}$,
\ie
$$
  \csys{\server_0}{\client_0} \st[\eta_0]
  \csys{\server_1}{\client_1} \st[\eta_1]
  \csys{\server_2}{\client_2} \st[\eta_2]
  \ldots
$$
where $\csys{\server}{\client} = \csys{\server_0}{\client_0}$ and
$\eta_i \in  \set{\tau} \cup \Rge$.

\begin{example}[Communication via shared medium]
  \label{ex:program+medium}
  We now outline how a model of the axioms \fwdAx
  can be used to model the interaction between
  programs that communicate via a shared communication
  channel. Let
  $$
    \begin{array}{lll}
      \serverA & \equiv & \text{\tt let x = rcv(a) in ()}
      \\
      \client  & \equiv & \text{\tt send(a,3);()}
    \end{array}
  $$
  where {\tt a} is some port, for instance $8080$.
  To express that~$\serverA$ can input any value over
    {\tt a} we give it the \LTS $ \serverA \st[ (\text{\tt a},{\tt v}) ]_{\sf c} \text{\tt ()}$ for every $v$,
  and to model that~$\client$ performs the output denoted by its syntax we give it the \LTS
  $\client \st[ \co{(\text{\tt a}, \text{\tt 3})} ] \text{\tt ()}$.
  In the \LTS of  $\serverA$ the subscript {\sf c} is a reminder that the transitions are of the control.
  As typical when using reduction semantics, we want to define the
  computations of~$\serverA$ together with a mutable state,
  \ie the communication medium.
  This is done via the parallel composition of \LTS\xspace {\em à la} \CCS, which
  lets us compose the \LTS of~$\serverA$ with the one~$\emptyMset$ defined  in \Cref{ex:MO}.
  Consider the term $\serverA \mid \emptyMset$, one possible execution is as follows:
  $$
    (\serverA \mid \emptyMset) \st[ (\text{\tt a}, \text{\tt v}) ]_{\sf m}
    (\serverA \mid \mset{ (\text{\tt a}, \text{\tt v}) })  \st[\tau]
    (\text{\tt ()} \mid \emptyMset)
  $$
  The left-most transition is the input whereby the medium stores a datum,
  and the~$\tau$ transition is the result of the interaction between~$\serverA$,
  which is ready to input on {\tt a} and the medium that is ready to output on the same port.
  Note that the transition by the memory is cunningly tagged with {\sf m}.
  To represent the interactions of an external observer, for instance a test,
  with~$\serverA$ through the medium it suffices to hide the actions of~$\serverA$. %
  To this end we use a version of the restriction operation $\nu$
  that operates only on the transitions tagged with {\sf c}, and
  consider $\serverB = (\nu \text{\tt a})( p \mid \emptyMset )$.
  Thanks to the restriction, the only interactions that~$\serverB$
  offers to the environment (\ie the tests) are the ones offered
  by the medium, which thus becomes the interface of~$\serverB$.
  First, the \LTS of this system belongs to the class \fwdAx.
  Second, thanks to the input transitions of the medium
  (which are visible), we obtain the following computation:
  $$
    \csys{\serverB}{ \client }  \st[\tau]
    \csys{(\nu \text{\tt a})( \serverA \mid \mset{ (\text{\tt a}, \text{\tt 3}) } )}{ \text{\tt ()} } \st[\tau]
    \csys{(\nu \text{\tt a})( \text{\tt ()} \mid \emptyMset)}{ \text{\tt ()} }
  $$
  These two transitions show how the value passes from the program~$\client$
  to the program~$\serverA$, which is inside to the process~$\serverB$,
  via the medium.\hfill\qed
\end{example}

\section{Weak traces and (un)zipping}
\label{sec:weak-transitions}
The statement of our result (\Cref{th:t-alt-charac-may-fwd})
depends on the notion of weak timed trace,
which we introduce and discuss in this section.
Let $\Actfin = \setof{\trace}{\trace \in \traceSet \land \trace \text{ has
      no two consecutive delays}}$.
By abuse of notation, we write~$0.\trace$ to mean~$\trace$.
Given a \TLTS $\lts{\States}{L}{\st}$, we define the weak transition relation
${\wt{}} \subseteq \States \times \Actfin \times \States$
as the least one that satisfies the following rules:
\begin{description}
  \item[\wtreflR] $\state \wt{\varepsilon} \state$,
  \item[\wttauR] $\state \wt{\trace} \stateB$ if $\state \st[\tau] \stateA$ and
        $\stateA \wt{\trace} \stateB$ for some $\state' \in \States$,
  \item[\wtmuR] $\state \wt{\mu s} \stateB$ if $\state \st[\mu] \stateA$ and
        $\stateA \wt{\trace} \stateB$ for some $\state' \in \States$,
  \item[\wttimeR]%
        \label{rule:wt-time}
        $\state \wt{\delay.\trace} \stateB$ if $\state
          \st[\delay-\delay'] \stateA$, $\stateA \wt{\delay'.\trace} \stateB$,
        and $\delay \neq \delay'$ for some $\delay' \in \Rge$ and $\state' \in
          \States$.
\end{description}
In \wttime rule, note that $\delay > 0$ as $\delay - \delay' > 0$ by $\delay
  \neq \delay'$.
As per usual, we write $\state \wt{\trace}$ to mean $\exists \stateA \suchthat \state
  \wt{\trace} \stateA$.
We now digress on a little technicality that will be useful to arrive at proofs by induction.
\begin{example}
  \label{ex:multiple-proofs-wt}
  Let $\genlts_\States$ be a \TLTS such that $\server \st[1] \serverB$ for some
  $\server, \serverB \in \States$. By \timeadditivity, there exists $\server'
    \in \States$ such that $\server \st[0.1] \server' \st[0.9] \serverB$. Then
  we prove that $\server \wt{1} \serverB$ via the following derivation trees:
  $$
    \inferrule*[right=\wttimeR]
    {\server \st[1] \serverB \\
      \inferrule*[right=\wtreflR]
      { }
      {\serverB \wt{\varepsilon} \serverB}
      \hspace{-15mm}}
    {\server \wt{1} \serverB}
    \qquad\qquad
    \inferrule*[right=\wttimeR]
    {\server \st[0.1] \server' \\
      \inferrule*[right=\wttimeR]
      {\server' \st[0.9] \serverB \\
        \inferrule*[right=\wtreflR]
        { }
        {\serverB \wt{\varepsilon} \serverB}
        \hspace{-15mm}}
      {\server' \wt{0.9} \serverB}
      \hspace{-15mm}}
    {\server \wt{1} \serverB}
  $$ \hfill\qed
\end{example}

\Cref{ex:multiple-proofs-wt} shows that, owing to time additivity,
$\server \wt{\trace} \server'$ can be proven via several derivation trees,
and this hampers proofs by direct rule induction.
We can still reason inductively as follows: we let $\card{\server \wt{\trace} \server'}$
denote the minimal height of all the derivation trees of $\server \wt{\trace} \server'$.
This minimum is well-defined because $\server \wt{\trace} \server'$ means that at least
one derivation exists, the height of every derivation tree is in $\N$,
and $(\N, <)$ is well-founded.



We now state and prove two lemmas that establish the logical
link between the semantics of parallel composition,
the notion of computation, and weak traces.
They are the unzipping of computations into weak traces, and the
converse, \ie zipping.
These lemmas are crucial to show \Cref{th:t-alt-charac-may-fwd}.
Albeit being standard, the presence of delays in transitions
makes the proofs somewhat delicate, and in \Cref{sec:mp} we will
see that since the assumption of \mp forces us to change
the semantics of parallel composition, adding \mp makes \Cref{lem:app:zipping} false.

\begin{lemma}[Unzipping]\label{lem:app:unzipping}\label{lem:unzipping}
  For every \TLTS $\genlts_\States$, $\genlts_\StatesB$, $\server, \server' \in
    \States$, $\client, \client' \in \StatesB$, $\delay \in \Rge$,
  $$\csys{\server}{\client} \wt{\delay} \csys{\server'}{\client'} \implies
    \thereexists \trace \in \Actfin \lsuchthat \server
    \wt{\trace} \server' \land \client \wt{\co{\trace}} \client'.$$
\end{lemma}
\begin{proof}
  We proceed by induction on the derivation of $\csys{\server}{\client}
    \wt{\delay} \csys{\server'}{\client'}$. The inductive case \wtmu is trivial.
  In the base case \wtrefl, $\csys{\server'}{\client'} = \csys{\server}{\client}
  $, we choose $\trace = \varepsilon$, and we conclude by \wtrefl.

  In the inductive case \wttau $\csys{\server}{\client} \st[\tau]
    \csys{\hat\server}{\hat\client} \wt{\delay} \csys{\server'}{\client'}$ for
  some $\hat\server \in \States$ and $\hat\client \in \StatesB$, the
  inductive hypothesis states that $\hat\server \wt{\trace'} \server'$ and
  $\hat\client \wt{\co{\trace'}} \client'$ for some $\trace' \in \Actfin$.
  Then we continue by case analysis on the rule used to derive the transition
  $\csys{\server}{\client} \st[\tau] \csys{\hat\server}{\hat\client}$.
  In the case \stauserver, we have that $\server \st[\tau] \hat\server$ and
  $\hat\client = \client$. Then it follows from \wttau that $\server
    \wt{\trace'} \server'$, thus we let $\trace = \trace'$.
  In the case \stauclient, we have that $\client \st[\tau] \hat\client$ and
  $\hat\server = \server$. Then by \wttau, we know that $\client
    \wt{\co{\trace'}} \client'$, thus we take $\trace = \trace'$.
  In the case \scom, we have that $\server \st[\mu] \hat\server$ and $\client
    \st[\co{\mu}] \hat\client$ for some $\mu \in \Act$. Then by \wtmu, we obtain
  that $\server \wt{\mu.\trace'} \server'$ and $\client \wt{\co{\mu.\trace'}}
    \client'$, thus we let $\trace = \mu.\trace'$.

  In the inductive case \wttime, we have that $\delay \in \Rg$ and
  $\csys{\server}{\client} \st[\delay-\delay'] \csys{\hat\server}{\hat\client}
    \wt{\delay'} \csys{\server'}{\client'}$ for some $\delay' \in \Rge$,
  $\hat\server \in \States$ and $\hat\client \in \StatesB$.
  The inductive hypothesis gives that $\hat\server \wt{\trace'}
    \server'$ and $\hat\client \wt{\co{\trace'}} \client'$ for some $\trace' \in
    \Actfin$. By case analysis, we deduce that $\server \st[\delay-\delay']
    \hat\server$ and $\client \st[\delay-\delay'] \hat\client$. Then, the
  results are given by \wttime.
\end{proof}

\begin{lemma}[Zipping]\label{lem:app:zipping}\label{lem:zipping}
  For every \TLTS $\genlts_\States$, $\genlts_\StatesB$, $\server, \server' \in
    \States$, $\client, \client' \in \StatesB$, $\trace \in \Actfin$,
  $$\server \wt{\trace} \server' \land \client \wt{\co{\trace}} \client' \imply
    \thereexists \delay \in \Rge \lsuchthat
    \csys{\server}{\client} \wt{\delay} \csys{\server'}{\client'}.$$
\end{lemma}
\begin{proof}
  We proceed by complete induction on $\card{\server \wt{\trace} \server'} +
    \card{\client \wt{\co{\trace}} \client'}$.
  In the base case $\card{\server \wt{\trace} \server'} +
    \card{\client \wt{\co{\trace}} \client'} = 0$, we have that $\server' =
    \server$ and $\client' = \client$, thus the conclusion follows by \wtrefl.

  In the inductive case $\card{\server \wt{\trace} \server'} +
    \card{\client \wt{\co{\trace}} \client'} = n + 1$ for some $n \in \N$, the
  inductive hypothesis states that for every $\server_1, \server_2 \in \States$,
  $\client_1, \client_2 \in \StatesB$, $\trace' \in \setS$,
  \begin{equation*}\label{ih:t-zipping}\tag{$IH$}
    \card{\server_1 \wt{\trace'} \server_2} +
    \card{\client_1 \wt{\co{\trace'}} \client_2} \leq n \implies
    \thereexists \delay' \in \Rge \lsuchthat
    \csys{\server_1}{\client_1} \wt{\delay'} \csys{\server_2}{\client_2}.
  \end{equation*}
  We continue by case analysis on the rule used to derive the reduction $\server
    \wt{\trace} \server'$.

  In the case \wtrefl, we have that $\server' = \server$, $\trace = \varepsilon$
  and $\card{\server \wt{\varepsilon} \server'} = 0$.
  Then we proceed by case analysis on the rule used to derive the reduction
  $\client \wt{\varepsilon} \client'$.
  The cases \wtrefl, \wtmu, and \wttime are trivial.
  In the case \wttau, we know that $\client \st[\tau] \hat\client$ and
  $\card{\hat\client \wt{\varepsilon} \client'} = n$ for some $\hat\client \in
    \StatesB$. Then by \eqref{ih:t-zipping}, we deduce that $\csys{\server}
    {\hat\client} \wt{\delay'} \csys{\server'}{\client'}$ for some $\delay' \in
    \Rge$, and the conclusion follows from \stauclient.

  In the case \wttau, we have that $\server \st[\tau] \hat\server$,
  $\card{\hat\server \wt{\trace} \server'} = n - m$,
  $\card{\client \wt{\co{\trace}} \client'} = m$ and $m \leq n$ for some $m
    \in \N$ and $\hat\server \in \States$. Therefore, $\csys{\hat\server}
    {\client} \wt{\delay'} \csys{\server'}{\client'}$ for some $\delay' \in
    \Rge$ follows by \eqref{ih:t-zipping}, then the result is deduced from
  \stauserver.

  In the case \wtmu, we have that $\trace = \mu.\trace'$, $\server \st[\mu]
    \hat\server$, $\card{\hat\server \wt{\trace'} \server'} = n - m$,
  $\card{\client \wt{\co{\mu.\trace'}} \client'} = m$ and $m \leq n$ for some $m
    \in \N$, $\mu \in \Act$, $\trace' \in \Actfin$ and $\hat\server \in
    \States$.
  Then we proceed by case analysis on the rule used to derive the reduction
  $\client \wt{\co{\mu.\trace'}} \client'$.
  The cases \wtrefl and \wttime are trivial.
  In the case \wttau, we know that $\client \st[\tau] \hat\client$ and
  $\card{\hat\client \wt{\co{\mu.\trace'}} \client'} = m - 1$ for some
  $\hat\client \in \StatesB$. Then \eqref{ih:t-zipping} implies that
  $\csys{\server}{\hat\client} \wt{\delay'} \csys{\server'}{\client'}$ for some
  $\delay' \in \Rge$, and the conclusion follows from \stauclient.
  In the case \wtmu, we know that $\client \st[\mu] \hat\client$ and
  $\card{\hat\client \wt{\co{\trace'}} \client'} = m - 1$ for some
  $\hat\client \in \StatesB$. Then from \eqref{ih:t-zipping}, we obtain that
  $\csys{\hat\server}{\hat\client} \wt{\delay'} \csys{\server'}{\client'}$ for
  some $\delay' \in \Rge$, and we conclude by \scom.

  In the case \wttime, we have that $\trace = \delay.\trace'$, $\server
    \st[\delay-\delay'] \hat\server$, $\card{\hat\server \wt{\delay'.\trace'}
      \server'} = n - m$, $\card{\client \wt{\co{\delay.\trace'}} \client'} = m$
  and $m \leq n$ for some $m \in \N$, $\delay \in \Rg$, $\delay' \in \Rge$,
  $\trace' \in \Actfin$ and $\hat\server \in \States$.
  Then we proceed by case analysis on the rule used to derive the reduction
  $\client \wt{\co{\delay.\trace'}} \client'$.
  The cases \wtrefl and \wtmu are trivial.
  In the case \wttau, we know that $\client \st[\tau] \hat\client$ and
  $\card{\hat\client \wt{\co{\delay.\trace'}} \client'} = m - 1$ for some
  $\hat\client \in \StatesB$. Then it follows from \eqref{ih:t-zipping} that
  $\csys{\server}{\hat\client} \wt{\delay_1} \csys{\server'}{\client'}$ for
  some $\delay_1 \in \Rge$ and the result is given by \stauclient.
  In the case \wttime, we know that $\client \st[\delay-\hat\delay]
    \hat\client$ and $\card{\hat\client \wt{\co{\hat\delay.\trace'}} \client'} =
    m - 1$ for some $\hat\delay \in \Rg$ and $\hat\client \in \StatesB$.
  If $\delay' = \hat\delay$ then $\csys{\hat\server}{\hat\client} \wt{\delay_1}
    \csys{\server'}{\client'}$ for some $\delay_1 \in \Rge$ by
  \eqref{ih:t-zipping}, and we conclude by \sdelay.
  If $\delay' < \hat\delay$ then we obtain that $\server
    \st[\delay-\hat\delay] \server_1 \st[\hat\delay-\delay'] \hat\server$ for
  some $\server_1 \in \States$ by the \timeadditivity axiom, then we have that
  $\card{\server_1 \wt{\hat\delay.\trace'} \server'} = n - m + 1$ by \wttime.
  Thus, \eqref{ih:t-zipping} implies that $\csys{\server_1}{\hat\client}
    \wt{\delay_1} \csys{\server'}{\client'}$ for some $\delay_1 \in \Rge$, and
  the conclusion follows from \sdelay.
  If $\hat\delay < \delay'$ then we obtain that $\client \st[\delay-\delay']
    \client_1 \st[\delay'-\hat\delay] \hat\client$ for some $\client_1 \in
    \StatesB$ by the \timeadditivity axiom, then we have that
  $\card{\client_1 \wt{\co{\delay'.\trace'}} \client'} = m$ by \wttime. Thus,
  \eqref{ih:t-zipping} implies that $\csys{\hat\server}{\client_1} \wt{\delay_1}
    \csys{\server'}{\client'}$ for some $\delay_1 \in \Rge$, and the conclusion
  follows from \sdelay.
\end{proof}

We conclude this section by stating in two lemmas
that the initial and final
states of weak timed traces are invariant under four manipulations
on the traces themselves.
The first lemma shows the impact of \outputfeedback:
a pair of labels comprising an output followed (weakly)
by the respective input can be omitted.
The second lemma ensures that in a trace, we can:
postpone any label~$\mu$,
make appear a name and its co-name, and merge delays,
without changing the state reached by the trace.
More formally, suppose that $\genlts_\States$ satisfies
\outputcommutativity and \fwdfeedback, and
that $\server, \server', \serverB \in \States$.
Then we have the following.
\begin{restatable}[Feedback]{lemma}{wtFeedback}\label{lem:t-feedback-with-tau}
  For every $\aa \in \Names$, $\trace \in \Actfin$,
  $\server \st[\co{\aa}] \server' \wt{\aa.\trace} \serverB
    \imply \server \wt{\trace} \serverB.$
\end{restatable}

\begin{restatable}[Trace morphisms]{lemma}{stTrace}\label{lem:t-delay}
  If $\genlts_\States \models \IB$,
  then for every
  $\trace_1 \in \Namesf$, and $\trace_3 \in \Actfin$,
  we have
  \begin{enumerate}
    \item \label{lem:t-delay-action-after-input}
          for every $\mu \in \Act$, $\server \st[\mu] \server'
            \wt{\trace_1.\trace_3} \serverB$ imply $\server \wt{\trace_1.\mu.\trace_3} \serverB$.
    \item \label{lem:t-delay-tau-after-input}
          for every $\aa \in \Names$, $\trace_2 \in \Namesf$, $\server
            \wt{\trace_1.\trace_2.\trace_3} \server'$ implies $\server
            \wt{\trace_1.\aa.\trace_2.\co{\aa}.\trace_3}\server'$.
    \item \label{lem:t-delay-time-after-input}
          for every $\delay, \delay' \in \Rge$, $\server \st[\delay] \server' \wt{\trace_1.\delay'.\trace_3} \serverB$
          imply $\server \wt{\trace_1.(\delay+\delay').\trace_3} \serverB$.
  \end{enumerate}
\end{restatable}

%% file: sanity-check-wt.tex
\subsection{Sanity check of weak timed traces}
\label{sec:sanity-check-wt}

The definition of our predicate~$\wt{\trace}$ is not standard, and in particular
it differs from~\cite[Definition~11.8]{reactive-systems}.
In spite of this definitional difference it extensionally coincides
with the predicate for weak timed traces predicate given in~\cite{reactive-systems}.
In this subsection we outline the proof of this fact,
the reader interested in the main results of the paper may thus skip reading it.

We denote by $\st[\tau]^*$ the reflexive and transitive closure of $\tau$-labelled transitions.
The weak transition relation used in \cite[Definition~11.8]{reactive-systems},
which we denote $\server \wtaceto{\alpha} \server'$ is defined only on single actions
as follows,
\begin{itemize}
  \item $\server \wtaceto{\tau} \serverB \liff \server \st[\tau]^* \serverB$,
  \item $\server \wtaceto{\mu} \serverB \liff \server \wtaceto{\tau} \server_1
          \st[\mu] \server_2 \wtaceto{\tau} \server$ for some $\server_1,
          \server_2 \in \States$,
  \item $\server \wtaceto{\delay} \serverB \liff \server \wtaceto{\tau}
          \server_1 \st[\delay_1] \serverB_1 \cdots \serverB_{n-1}
          \wtaceto{\tau} \server_n \st[\delay_n] \serverB_n \wtaceto{\tau}
          \serverB$ and $\delay = \sum_{i=1}^n \delay_i$ for some $n \in \N$,
        $\delay_1, \dots, \delay_n \in \Rge$, and $\server_1, \serverB_1, \dots,
          \server_n, \serverB_n \in \States$.
\end{itemize}
We lift this weak transition to finite traces $\trace \in \Actfin$ such that
$\trace \neq \varepsilon$ in the standard way:
\begin{equation}\label{eq:aceto}
  \server
  \wtaceto{\trace} \server' \liff \server \wtaceto{\lambda_1} \server_1 \dots
  \server_{n-1} \wtaceto{\lambda_n} \server' \land \trace = \lambda_1 \dots
  \lambda_n
\end{equation}
for some $n \in \N$, $\lambda_1, \dots, \lambda_n \in \actR$, and
$\server_1, \dots, \server_{n-1} \in \States$.

Let \TLTS $\genlts_\States$, and $\server, \serverB \in \States$.
Inductions on the derivations of  $\server
  \wt{\mu} \serverB$ and  $\card{\server \wtaceto{\mu} \serverB}$
let us prove a correspondence on visible actions,
while the one about delays instead requires some work.

\begin{lemma}\label{lem:app:aceto-act}
  For every
  $\mu \in \Act$, $\server \wt{\mu} \serverB$ if and only if $\server
    \wtaceto{\mu} \serverB$.
\end{lemma}

\begin{lemma}\label{lem:app:aceto-delay}
  For every
  $\delay
    \in \Rge$, $\server \wt{\delay} \serverB$ if and only if $\server
    \wtaceto{\delay} \serverB$.
\end{lemma}
\begin{proof}
  For the {\em only if} implication we proceed by induction on $\server
    \wt{\delay} \serverB$. The inductive case \wtmu is trivial.
  In the base case \wtrefl, we have that $\delay = 0$ and $\serverB = \server$,
  thus $\server \wtaceto{0} \serverB$ by reflexivity of $\st[\tau]^*$.
  In the inductive case \wttau, we have that $\server \st[\tau] \server'
    \wt{\delay} \serverB$ for some $\server' \in \States$ and the inductive
  hypothesis gives that $\server' \wtaceto{\delay} \serverB$. Therefore,
  $\server \wtaceto{\delay} \serverB$ follows by transitivity of
  $\st[\tau]^*$.
  In the inductive case \wttime, we have that $\delay \in \Rg$, $\server
    \st[\delay-\delay'] \server' \wt{\delay'} \serverB$ for some $\delay' \in
    \Rge$ and $\server' \in \States$ and the inductive hypothesis gives that
  $\server' \wtaceto{\delay'} \serverB$. Therefore, $\server \wtaceto{\delay}
    \serverB$ follows by reflexivity of $\st[\tau]^*$.

  For the {\em if} implication, we proceed by induction on
  $\card{\server \wtaceto{\delay} \serverB}$.
  In the base case $\card{\server \wtaceto{\delay} \serverB} = 0$, we have that
  $\delay = 0$ and $\server = \serverB$, thus we conclude by \wtrefl.
  %
  %
  %
  %
  In the inductive case $\card{\server \wtaceto{\delay} \serverB} = n + 1$ for
  some $n \in \N$, we have that $\server \st[\tau]^* \server_1 \st[\delay_1]
    \serverB_1$ and $\serverB_1 \wtaceto{\delay - \delay_1} \serverB$.
  If $\server = \server_1$ then
  $\card{\serverB_1 \wtaceto{\delay - \delay_1} \serverB} = n$ and the
  inductive hypothesis gives that $\serverB_1 \wt{\delay-\delay_1} \serverB$,
  thus we conclude by \wttime.
  Otherwise, $\server \st[\tau] \server' \st[\tau]^* \server_1$ for some
  $\server' \in \States$ and $\card{\server' \wtaceto{\delay} \serverB} = n$
  then the inductive hypothesis gives that $\server' \wt{\delay} \serverB$,
  thus we conclude by \wttau.
\end{proof}

An induction on~$\trace$ using \Cref{eq:aceto,lem:app:aceto-delay,lem:app:aceto-act}
imply the correspondence we are after.
\begin{restatable}{lemma}{ailsTraceEquiv}\label{lem:ails-trace-equiv}
  For every
  $\trace \in \Actfin$, if $\trace \neq \varepsilon$ then
  $\server \wt{\trace} \serverB \liff \server \wtaceto{\trace} \serverB.$
\end{restatable}

%% file: result.tex
\begin{table*}
  \refstepcounter{table}
  \hrulefill\\
  $\forall \trace \in \Actfin$, $\forall \mu \in \Act$, $\forall \aa \in
    \Names$, $\forall \delay \in \Rg$, $\forall 0 \leq \delay' \leq \delay$,
  $\forall \alpha \in \ActR$, $\forall \client \in \StatesC$,
  \begin{enumerate}[(1)]
    \item\label{t-gen-spec-bad}
          $\bad{\testtrace{\trace}}$ if and only if $\trace \in \Namesf$
    \item\label{t-gen-spec-eps}
          $\testtrace{\varepsilon} \Nst{\alpha}$
    \item\label{t-gen-spec-mu-lts-co}
          $\testtrace{\mu.\trace} \st[\co{\mu}] \testtrace{\trace}$
    \item\label{t-gen-spec-out-mu-inp}
          $\testtrace{\co{\aa}.\trace} \st[\alpha] \client$ implies $\alpha =
            \aa$ and $\client = \testtrace{\trace}$
    \item\label{t-gen-spec-delay-lts-co}
          $\testtrace{\delay.\trace} \st[\delay-\delay']
            \testtrace{\delay'.\trace}$
    \item\label{t-gen-spec-delay-mu-inp}
          $\testtrace{\delay.\trace} \st[\alpha] \client$ implies $\alpha \leq
            \delay$ and $\client = \testtrace{(\delay-\alpha).\trace}$
  \end{enumerate}
  \addtocounter{table}{-1}
  \caption{Axioms for (the function that generates) tests to prove completeness.}
  \label{tab:prop-tt}
  \hrulefill
\end{table*}


\section{The \maypreorder coincides with trace inclusion}
\label{sec:result}

Our aim is to prove that whenever two processes $\serverA, \serverB$
are in \fwdAx and the tests are in \fdbAx,
we have $\serverA \mayfleq \serverB$
if and only if the weak timed traces of~$\serverA$
are also weak timed traces of~$\serverB$.
First, we assume a predicate $\badSym$ over tests.
Second, we say that a computation
\begin{equation}
  \label{eq:computation}
  \csys{\server}{\client} = \csys{\server_0}{\client_0} \st[\eta_0]
  \csys{\server_1}{\client_1} \st[\eta_1] \csys{\server_2}{\client_2}
  \st[\eta_2] \ldots
\end{equation}
\emph{fails} if there exists an $i \in \N$
such that $\bad{\client_i}$, \ie if something bad happens (to the test) in it.

In the following definition we slightly abuse the notation:
for any \TLTS $\genlts$ with set of states $X$,
we write $\client \in \genlts$ in place of $\client \in X$.
\begin{definition}[\maypreorder]%
  \label{def:may-fail}
  \label{def:may-fail-preorder}
  We write $\MayFn{\server}{\client}{n}$ if there exists a computation of
  $\csys{\server}{\client}$ that is failed with $\bad{\client_n}$,
  and we write
  $\MayF{\server}{\client}$
  whenever 
  $\MayFn{\server}{\client}{n}$ for some $n$.

  We let $\server \mayfleq[\genlts] \serverB$ whenever
  $\MayF{\server}{\client}$ implies $\MayF{\serverB}{\client}$
  for every test $\client \in \genlts$.
\end{definition}
\noindent
Note that $\mayfleq[\genlts]$ denotes in fact a function of $\genlts$.
This parametrisation of the contextual preorder under scrutiny \wrt
the \TLTS of clients is analogous to \cite[Definition 2]{bernardi:hal-05602369},
and it will be convenient to state the hypothesis sufficient to prove
the completeness of the alternative characterisation,
which we define next.

\begin{definition}[Trace inclusion]
  \label{def:traceleq}
  We write $\serverA \traceleq \serverB$ whenever for every
  $s \in \Actfin$, if $\serverA \wt{s}$ then $\serverB \wt{s}$.
\end{definition}

To characterise $\mayfleq$ via $\traceleq$ we
will use \Cref{lem:unzipping}, \Cref{lem:zipping}
and one key property that pertains to suitable family of tests.
The definition of this family is delicate.
Since we do not work with any specific calculus,
following \cite{DBLP:conf/esop/BernardiCLS25,bernardi:hal-05602369},
instead of giving concrete tests, we present a set of axioms for
a function that generates \TLTS (\ie tests), that are {\em sufficient}
for our purposes.

Given a \TLTS $\genlts_C$, we write $\genlts_C \models \axcmpl$
if the following conditions are true:
\begin{enumerate}[(1)]
\item $\genlts_C \vDash \OD \wedge \OT \wedge \OCF \wedge \BOD$, and
  \item there exist a predicate $\opBad: C \rightarrow {\tt bool}$
and a function $\testtraceSym : \Actfin \rightarrow C$
that satisfy the axioms in \Cref{tab:prop-tt}.
\end{enumerate}

The function~$\testtraceSym$ entailed by \axcmpl\
generates the tests (\ie \TLTS)
whose behavioural properties are described in \Cref{tab:prop-tt},
and that are necessary and sufficient for our purposes.
As for their behaviours, thanks to the axioms
\ref{t-gen-spec-bad},
\ref{t-gen-spec-mu-lts-co}, and
\ref{t-gen-spec-delay-lts-co} in \Cref{tab:prop-tt},
a test $\testtrace{\trace}$ can perform entirely
the dual of~$\trace$ and thereby reach a $\opBad$ state
(\ie \Cref{lem:tt-trace-bad}).


The axioms in \Cref{tab:prop-tt} let us prove the technical
Lemmas (\ref{lem:tt-trace-bad}) - (\ref{lem:tt-delay})
and \Cref{prop:t-trace-test} about tests.
We defer their proofs to \Cref{sec:properties-tests}.
The next five facts apply to any \TLTS $\genlts_C$
that satisfies \axcmpl, and for brevity we omit the
universal quantification on $\trace \in \Actfin$ from
the statements.

\begin{restatable}{lemma}{ttTraceBad}\label{lem:tt-trace-bad}
  There exists $\client \in \StatesC$ such that
  $\testtrace{\trace} \wt{\co{\trace}} \client$ and $\bad{\client}$.
\end{restatable}

The next three facts pertain to traces that start with a finite
prefix $s_1$ that contains only input actions.

\begin{restatable}{lemma}{ttAction}\label{lem:tt-action}
  For every
  $\mu \in \Act$, $\client \in \StatesC$, if
  $\testtrace{\trace} \st[\mu] \client$ then there exist two traces $\trace_1
    \in \Namesf$ and $\trace_2 \in \Actfin$ such that $\trace = \trace_1.
    \co{\mu}.\trace_2$ and $\client = \testtrace{\trace_1.\trace_2}$.
\end{restatable}

\begin{restatable}{lemma}{ttTau}\label{lem:tt-tau}
  For every
  $\client \in \StatesC$, if $\testtrace{\trace}
    \st[\tau] \client$ then there exist three traces $\trace_1, \trace_2 \in \Namesf$, $\trace_3 \in \Actfin$, and an action $\aa \in \Names$ such that $\trace =
    \trace_1.\aa.\trace_2.\co{\aa}.\trace_3$ and $\client =
    \testtrace{\trace_1.\trace_2.\trace_3}$.
\end{restatable}

In the following lemma, the operator $\cdot$ denotes language concatenation.
For instance, the somewhat unfriendly notation~$\traceSetAct$ merely denotes
the set of all finite words over~$\Act \cup \Rg$ that
\begin{inparaenum}[(i)]
  \item start with no delay, and
  \item have no two consecutive delays.
\end{inparaenum}
\begin{restatable}{lemma}{ttDelay}\label{lem:tt-delay}
  For every
  $\delay \in \Rg$, $\client \in \StatesC$,
  if $\testtrace{\trace} \st[\delay] \client$
  then there exist a trace $\trace_1 \in \Namesf$,
  a trace
  $\trace_2 \in \traceSetAct$,
  and a delay $\delay' \in \Rge$ such that $\trace =
    \trace_1.(\delay+\delay').\trace_2$ and $\client =
    \testtrace{\trace_1.\delay'.\trace_2}$.
\end{restatable}

We now prove the key property of the tests that satisfy the axioms in \Cref{tab:prop-tt}:
the fact that a process $\server$ may fail a test $\testtrace{s}$
is logically equivalent to $\server$ performing the weak timed trace~$s$.
\begin{restatable}{proposition}{keyproposition}\label{prop:t-trace-test}
  For every
  \TLTS $\genlts_\States \models \OCM \wedge \FFB \wedge \IB$,
  $\server \in \States$,
  $\server \wt{\trace}$ iff $\MayF{\server}{\testtrace{\trace}}$.
\end{restatable}
\begin{proof}
  Suppose $\server \wt{\trace}$. Since \Cref{lem:tt-trace-bad} implies that
  $\testtrace{\trace} \wt{\co{\trace}} \client$ and $\bad{\client}$ for some
  $\client \in \StatesC$, the conclusion follows from \Cref{lem:zipping}.

  Conversely, suppose that $\MayF{\server}{\testtrace{\trace}}$. We proceed by
  induction on $n$ such that $\MayFn{\server}{\testtrace{\trace}}{n}$.
  In the base case $n = 0$, we have that $\bad{\testtrace{\trace}}$. Then by
  \Cref{t-gen-spec-bad}, we know that $\trace \in \Namesf$, therefore the
  result follows from \boom axiom.

  In the inductive case $n = m + 1$ for some $m \in \N$, the inductive
  hypothesis states that for every $\server' \in \States$, $\trace' \in
    \Actfin$,
  \begin{equation*}\label{ih:t-trace-test}\tag{$IH$}
    \MayFn{\server'}{\testtrace{\trace'}}{m} \implies \server' \wt{\trace'}.
  \end{equation*}
  We have that $\csys{\server}{\testtrace{\trace}} \st[\eta] \csys{\hat\server}
    {\client}$ and $\MayFn{\hat\server}{\client}{m}$ for some $\hat\server \in
    \States$ and $\client \in \StatesC$.
  Then we continue by case analysis on the rule used to derive the transition
  $\csys{\server}{\testtrace{\trace}} \st[\eta] \csys{\hat\server}{\client}$.
  In the case \stauserver, we have that $\server \st[\tau] \hat\server$ and
  $\client = \testtrace{\trace}$. Then \eqref{ih:t-trace-test} implies that
  $\hat\server \wt{\trace}$, and the conclusion follows from \wttau.

  In the case \stauclient, we have that $\hat\server = \server$ and
  $\testtrace{\trace} \st[\tau] \client$. Then it follows from \Cref{lem:tt-tau}
  that $\trace = \trace_1.\aa.\trace_2.\co{\aa}.\trace_3$ and $\client =
    \testtrace{\trace_1.\trace_2.\trace_3}$ for some $\trace_1, \trace_2 \in
    \Namesf$, $\aa \in \Names$ and $\trace_3 \in \Actfin$. Then
  \eqref{ih:t-trace-test} gives that $\server \wt{\trace_1.\trace_2.\trace_3}$.
  Moreover, \boom axiom implies that $\server \st[\aa] \serverB \st[\co{\aa}]
    \server$ for some $\serverB \in \States$, therefore it follows from applying
  \Cref{lem:t-delay}\eqref{lem:t-delay-tau-after-input}.

  In the case \scom, we have that $\server \st[\mu] \hat\server$ and
  $\testtrace{\trace} \st[\co{\mu}] \client$. Then \Cref{lem:tt-action} implies
  that $\trace = \trace_1.\mu.\trace_2$ and $ \client =
    \testtrace{\trace_1.\trace_2}$ for some $\trace_1 \in \Namesf $ and
  $\trace_2 \in \Actfin$. It follows from \eqref{ih:t-trace-test} that
  $\hat\server \wt{\trace_1.\trace_2}$, and the conclusion follows from
  \Cref{lem:t-delay}\eqref{lem:t-delay-action-after-input}.

  In the case \sdelay, we have that $\server \st[\delay] \hat\server$ and
  $\testtrace{\trace} \st[\delay] \client$. Then \Cref{lem:tt-delay} gives
  that $\trace = \trace_1.(\delay+\delay').\trace_2$ and $\client =
    \testtrace{\trace_1.\delay'.\trace_2}$ for some $\trace_1 \in \Namesf$,
  $\delay' \in \Rge$ and $\trace_2 \in \traceSetAct$. Then
  \eqref{ih:t-trace-test} gives that
  $\hat\server \wt{\trace_1.\delay'.\trace_2}$, and we conclude by
  \Cref{lem:t-delay}\eqref{lem:t-delay-time-after-input}.
\end{proof}

We are at last ready to prove the alternative characterisation of the \maypreorder.
\begin{restatable}{theorem}{thmMay}
  \label{th:t-alt-charac-may-fwd}
  For every \TLTS
  $\genlts_\States, \genlts_\StatesB, \genlts_C$, and $\serverA \in \States$, $\serverB \in \StatesB$,
    \begin{enumerate}[(i)]
    \item\label{pt:soundness}%
      if $\serverA \traceleq \serverB$ then $\serverA \mayfleq[\genlts_C] \serverB$;
    \item\label{pt:completeness}%
      if $\genlts_\States, \genlts_\StatesB \models \OCM \wedge \FFB
      \wedge \IB$ and $\genlts_C \models \axcmpl$ then
      $\serverA \mayfleq[\genlts_C]  \serverB$ implies $\serverA \traceleq \serverB$.
    \end{enumerate}
\end{restatable}
\begin{proof}
  To prove~\ref{pt:soundness} suppose that $\serverA \traceleq \serverB$,
  and let 
  $\MayF{\server}{\client}$ for some client $\client \in C$.
  We have to show that $\MayF{\serverB}{\client}$.
  First we apply \Cref{lem:unzipping} to unzip a failed computation of
  $\csys{\server}{\client}$. This gives us $\server \wt{\trace}$ and $\client
    \wt{\co{\trace}} \client'$ together with $\bad{\client'}$ for some $\trace \in
    \Actfin$ and $\client' \in \StatesC$.
    The hypothesis implies that $\serverB \wt{\trace} \serverB'$ for some $\serverB'$,
    and an application of
    \Cref{lem:zipping} shows that $ \csys{\serverB}{\client} \wt{\delay} \csys{\serverB'}{\client'}$ for some delay $\delay \in \Rge$.
    We have thus the required $\MayF{\serverB}{\client}$, because  $\bad{\client'}$.

    To prove~\ref{pt:completeness} suppose $\server\mayfleq[\genlts_C]  \serverB$,
    and let a trace $\trace \in \Actfin$ such that $\server \wt{\trace}$.
  We have to show that $\serverB \wt{\trace}$.
  Thanks to the assumptions on the \TLTS $\genlts_\States, \genlts_\StatesB, \genlts_C$,
  we can apply \Cref{prop:t-trace-test} to $\server$ and $\trace$,
  thereby obtaining $\MayF{\server}{\testtrace{\trace}}$, and thus
  the hypothesis $\serverA \mayfleq[\genlts_C]  \serverB$ implies that $\MayF{\serverB}{\testtrace{\trace}}$.
  We conclude via another application of \Cref{prop:t-trace-test}.
\end{proof}
  
Since \OCM, \FFB and \IB are axioms of \fwdAx,
and in this class there are enough \LTS to satisfy \axcmpl,
we have that \Cref{th:t-alt-charac-may-fwd}
holds for \obaTFW. The asymmetric presentation of the soundness and of
the completeness statements is useful to stress the generality of
former, and to highlight the role of \axcmpl.

%% file: appendix-prop-tests.tex
\subsection{Proofs of test properties}
\label{sec:properties-tests}

This is a technical subsection in which we prove the lemmas
we have stated and used to prove \Cref{th:t-alt-charac-may-fwd}.
They are all properties of the behaviours of tests.
A reader interested in the gist of this paper need not
study the following proofs.

\ttTraceBad*
\begin{proof}
  We proceed by induction on the structure of $\trace$.
  In the base case $\trace = \varepsilon$, we let $\client =
    \testtrace{\varepsilon}$, then have that $\bad{\testtrace{\varepsilon}}$ by
  \Cref{t-gen-spec-bad}, and we conclude by \wtrefl.

  In the inductive case $\trace = \lambda.\trace'$ for some $\lambda \in \actR$
  and $\trace' \in \Actfin$, the inductive hypothesis gives that
  $\testtrace{\trace'} \wt{\co{\trace'}} \client$ and $\bad{\client}$ for some $\client \in \StatesC$. If $\lambda = \mu$ for some
  $\mu \in \Act$ then \Cref{t-gen-spec-mu-lts-co} gives that
  $\testtrace{\mu.\trace'} \st[\co{\mu}] \testtrace{\trace'}$, thus the
  conclusion follows from \wtmu. Otherwise, $\lambda = \delay$ for some $\delay
    \in \Rg$, then \Cref{t-gen-spec-delay-lts-co} implies that
  $\testtrace{\delay.\trace'} \st[\delay] \testtrace{\trace'}$, thus the conclusion follows from \wttime.
\end{proof}
\ttAction*

\begin{proof}
  Let $\mu \in \Act$. We proceed by induction on the structure of $\trace$.
  The base case $\trace = \varepsilon$ is trivial from \Cref{t-gen-spec-eps}.

  In the inductive case $\trace = \lambda.\trace'$ for some $\lambda \in \actR$
  and $\trace' \in \Actfin$, the inductive hypothesis states that for every
  $\client' \in \StatesC$,
  \begin{equation*}\label{ih:tt-action}\tag{$IH$}
    \testtrace{\trace'} \st[\mu] \client' \implies \exists \trace_1' \in
    \Namesf, \trace_2' \in \Actfin \suchthat \trace' = \trace_1'.\co{\mu}.
    \trace_2' \land \client' = \testtrace{\trace_1'.\trace_2'}.
  \end{equation*}
  We continue by case analysis on whether $\lambda \in \Act$ or $\lambda \in \Rg
  $. The second case is trivial by \Cref{t-gen-spec-delay-mu-inp}.

  In the first case, $\lambda = \mu'$ for some $\mu' \in \Act$, then we proceed
  by case analysis on whether $\mu' \in \Names$ or $\co{\mu'} \in \Names$.
  If $\mu' = \co{\aa}$ for some $\aa \in \Names$ then it follows from
  \Cref{t-gen-spec-out-mu-inp} that $\mu = \aa$ and $\client =
    \testtrace{\trace'}$, thus we choose $\trace_1 = \varepsilon$ and $\trace_2
    = \trace'$.

  Otherwise, $\mu' = \aa$ for some $\aa \in \Names$, we have that
  $\testtrace{\aa.\trace'} \st[\co{\aa}] \testtrace{\trace'}$ by
  \Cref{t-gen-spec-mu-lts-co}.
  If $\mu = \co{\aa}$ then \outputdeterminacy axiom implies that $\client =
    \testtrace{\trace'}$, and we let $\trace_1 = \varepsilon$ and $\trace_2 =
    \trace'$.
  Otherwise, \outputconfluence axiom implies that $\client \st[\co{\aa}]
    \client_1$ and $\testtrace{\trace'} \st[\mu] \client_1$ for some $\client_1
    \in \StatesC$. Then \eqref{ih:tt-action} gives that $\trace'= \trace_1'.
    \co{\mu}.\trace_2'$ and $\client_1 = \testtrace{\trace_1'.\trace_2'}$ for
  some $\trace_1' \in \Namesf$ and $\trace_2' \in \Actfin$. Since
  $\testtrace{\aa.\trace_1'.\trace_2'} \st[\co{\aa}]
    \testtrace{\trace_1'.\trace_2'}$ by \Cref{t-gen-spec-mu-lts-co},
  \outputdeterminacyinv axiom implies that $\client =
    \testtrace{\aa.\trace_1'.\trace_2'}$, thus we let $\trace_1 = \aa.\trace_1'$
  and $\trace_2 = \trace_2'$.
\end{proof}
\ttTau*
\begin{proof}
  We proceed by induction on $\trace$.
  The base case $\trace = \varepsilon$ is trivial from \Cref{t-gen-spec-eps}.

  In the inductive case $\trace = \mu.\trace'$ for some $\mu \in \Act$ and
  $\trace' \in \Actfin$, the inductive hypothesis states that for every
  $\client' \in \StatesC$,
  \begin{multline*}\label{ih:tt-internal-action}\tag{$IH$}
    \testtrace{\trace'} \st[\tau] \client' \implies \exists \trace_1', \trace_2'
    \in \Namesf$, $\aa' \in \Names$, $\trace_3' \in \Actfin \suchthat
    \trace' = \trace_1'.\aa'.\trace_2'.\co{\aa'}.\trace_3' \land \client' =
    \testtrace{\trace_1'.\trace_2'.\trace_3'}.
  \end{multline*}
  Then we continue by case analysis on whether $\mu \in \Names$ or $\co{\mu} \in
    \Names$.
  If $\mu = \co{\ab}$ for some $\ab \in \Names$ then it follows from
  \Cref{t-gen-spec-out-mu-inp} that $\testtrace{\co{\ab}.\trace'} \stable$, therefore
  the conclusion is trivial.

  Otherwise, $\mu = \ab$ for some $\ab \in \Names$, we have that
  $\testtrace{\ab.\trace'} \st[\co{\ab}] \testtrace{\trace'}$ by
  \Cref{t-gen-spec-mu-lts-co}. It follows from \outputtau axiom that either $\client
    \st[\co{\ab}] \client_1$ and $\testtrace{\trace'} \st[\tau] \client_1$ for
  some $\client_1 \in \StatesC$, or $\testtrace{\trace'} \st[\ab] \client$.
  In the first case, \eqref{ih:tt-internal-action} gives that $\trace' =
    \trace_1'.\aa'.\trace_2'.\co{\aa'}.\trace_3'$ and $\client_1 =
    \testtrace{\trace_1'.\trace_2'.\trace_3'}$ for some $\trace_1', \trace_2'
    \in \Namesf$, $\aa' \in \Names$ and $\trace_3' \in \Actfin$. Since
  $\testtrace{\ab.\trace_1'.\trace_2'.\trace_3'} \st[\co{\ab}]
    \testtrace{\trace_1'.\trace_2'.\trace_3'}$ by \Cref{t-gen-spec-mu-lts-co},
  \outputdeterminacyinv axiom implies that $\client =
    \testtrace{\ab.\trace_1'.\trace_2'.\trace_3'}$, thus we choose $\trace_1 =
    \ab.\trace_1'$, $\trace_2 = \trace_2'$, $\aa = \aa'$ and $\trace_3 =
    \trace_3'$.
  In the second case, \Cref{lem:tt-action} implies that $\trace' = \trace_1'.
    \co{\ab}.\trace_2'$ and $\client = \testtrace{\trace_1'.\trace_2'}$ for some
  $\trace_1' \in \Namesf$ and $\trace_2' \in \Actfin$, thus we let $\trace_1 =
    \varepsilon$, $\trace_2 = \trace_1'$, $\aa = \ab$ and $\trace_3 =
    \trace_2'$.

  The inductive case $\trace = \delay.\trace'$ for some $\delay \in \Rg$ and
  $\trace' \in \traceSetAct$ is trivial by \Cref{t-gen-spec-delay-mu-inp}.
\end{proof}
\ttDelay*
\begin{proof}
  Let $\delay \in \Rg$. We proceed by induction on $\trace$.
  The base case $\trace = \varepsilon$ is trivial from \Cref{t-gen-spec-eps}.

  In the inductive case $\trace = \mu.\trace'$ for some $\mu \in \Act$ and
  $\trace' \in \Actfin$, the inductive hypothesis states that for every
  $\client' \in \StatesC$,
  \begin{multline*}\label{ih:tt-delay}\tag{$IH$}
    \testtrace{\trace'} \st[\delay] \client' \implies \exists \trace_1' \in
    \Namesf, \delay_1 \in \Rge, \trace_2' \in \traceSetAct \suchthat \\
    \trace' = \trace_1'.(\delay+\delay_1).\trace_2' \land \client' =
    \testtrace{\trace_1'.\delay_1.\trace_2'}.
  \end{multline*}
  Then we continue by case analysis on whether $\mu \in \Names$ or $\co{\mu}
    \in \Names$.
  If $\mu = \co{\aa}$ for some $\aa \in \Names$ then it follows from
  \Cref{t-gen-spec-out-mu-inp} that the result is trivial.

  Otherwise, $\mu = \aa$ for some $\aa \in \Names$, we have that
  $\testtrace{\aa.\trace'} \st[\co{\aa}] \testtrace{\trace'}$ by
  \Cref{t-gen-spec-mu-lts-co}.
  Since \outputconfluence axiom implies that $\client \st[\co{\aa}] \client_1$
  and $\testtrace{\trace'} \st[\delay] \client_1$ for some $\client_1 \in
    \StatesC$. Then \eqref{ih:tt-action} gives that $\trace'= \trace_1'.
    (\delay+\delay_1). \trace_2'$ and $\client_1 =
    \testtrace{\trace_1'.\delay_1.\trace_2'}$ for some $\trace_1' \in \Namesf$,
  $\delay_1 \in \Rge$ and $\trace_2' \in \traceSetAct$. Since
  $\testtrace{\aa.\trace_1'.\delay_1.\trace_2'}
    \st[\co{\aa}] \testtrace{\trace_1'.\delay_1.\trace_2'}$ by
  \Cref{t-gen-spec-mu-lts-co}, \outputdeterminacyinv axiom implies that $\client =
    \testtrace{\aa.\trace_1'.\delay_1.\trace_2'}$, thus we let $\trace_1 = \aa.
    \trace_1'$, $\delay' = \delay_1$ and $\trace_2 = \trace_2'$.

  In the inductive case $\trace = \hat\delay.\trace'$ for some $\hat\delay \in
    \Rg$ and $\trace' \in \traceSetAct$, we have that $0 \leq \delay \leq
    \hat\delay$ and $\client = \testtrace{(\hat\delay-\delay).\trace'}$ by
  \Cref{t-gen-spec-delay-mu-inp}. Therefore, we choose $\trace_1 = \varepsilon$,
  $\delay' = \hat\delay - \delay$ and $\trace_2 = \trace'$.
\end{proof}

%% file: maximal-progress.tex
\newcommand{\nosync}[3]{\mathsf{NoSync}(#1,#2,#3)}

\section{Maximal progress}
\label{sec:mp}
We now shift our attention to the \mp axiom, which is given in
\Cref{eq:maximal-progress}.
This property ensures that $\tau$-transitions have priority
over delay transitions, meaning that time is not allowed to
elapse whenever an internal action is enabled.
This assumption is typical in the context of process algebras
for instance \cite[Chapter 9]{reactive-systems} and
\cite{timedcsp03,testingtimedCCS,DBLP:journals/iandc/HennessyR95},
and it requires modifying the
definition of parallel composition, to ensure that if
both $\server$ and $\client$ enjoy $\mp$ so does their composition. 
To see why,
suppose that $\server$ can perform a delay $\delay$ and an action $\aa$,
and that $\client$ can perform the same delay $\delay$ and
the co-action $\co{\aa}$, and that both satisfy \mp.
Using the semantics given in  \Cref{fig:rules-STS},
applying \sdelay and \scom, one can prove that
$\csys{\server}{\client}$ can perform both a delay transition
and an internal transition, thus $\csys{\server}{\client}$ does
  {\em not} satisfy \mp.
This issue is addressed by strengthening the \sdelay rule as follows:
\begin{center}
  $\inferrule*[right=\sdelayMP]
    {
      \server \st[\delay] \server'
      \\
      \client \st[\delay] \client'
      \\
      \nosync{\server}{\client}{\delay}
    }
    {\csysmp{\server}{\client} \st[\delay] \csysmp{\server'}{\client'}}$
\end{center}
\noindent
where, as defined on~\cite[pag. 170]{reactive-systems}, $\nosync{\server}{\client}{\delay}$ means that
$$
  \forall \delay' < \delay, \forall \server', \forall \client'
  \wehavethat
  \text{if }
  \server \st[\delay'] \server'
  \text{ and }
  \client \st[\delay'] \client'
  \text{ then }
  \csysmp{\server'}{\client'}\Nst{\tau}
$$
The predicate $\nosync{\server}{\client}{\delay}$ in rule \sdelayMP
ensures that the parallel composition
cannot perform any~$\tau$-transition prior to~$\delay$
time units having passed, therefore enforcing maximal progress.

We now define the operational semantics of the composition $\csysmp{\server}{\client}$ by induction,
via the rules in \Cref{fig:rules-STS}, but replacing \sdelay with \sdelayMP, and use the operator
$\csysmp{-}{-}$ to define a suitable contextual preorder.
\begin{definition}
  \label{def:may-fail-mp}
  We write $\MayFmp{\server}{\client}$
  whenever there exists a computation of
  $\csysmp{\server}{\client}$ that fails
  (in the sense given below \Cref{eq:computation}),
  and
  we let $\server \mayfleqmp[\genlts] \serverB$ whenever
  for every test $\client \in \genlts$ we have that
  $\MayFmp{\server}{\client}$ implies $\MayFmp{\serverB}{\client}$.
\end{definition}

\Cref{lem:zipping} does not hold for the operator~$\csysmp{-}{-}$.

\begin{example}
  \label{counter-zipping}
  We show that for some trace $s$ and $q,r$ such that
  $ q\wt{s} q'$ and $r \wt{\co{s}} r'$
  it is {\em not} true that
  $ \csysmp{q}{r} \wt{\delay} \csysmp{q'}{r'}$ for some $\delay \in \Rge$.
  Consider the following two \TLTS
  (where non-countable amount of delay transitions due to \timeAx are omitted):
  \begin{center}
    \begin{tikzcd}
      \serverB_0 \arrow[r, "1"] \arrow[d, "\aa"]
      & \serverB_1
      \\
      \serverB_2
    \end{tikzcd}
    \quad \quad
    \begin{tikzcd}
      \client_0 \arrow[r, "1"] \arrow[d, "\co{\aa}"]
      & \client_1
      \\
      \client_2
    \end{tikzcd}
  \end{center}
  Both \TLTS satisfy trivially the \mp axiom,
  because they contain no~$\tau$ transition.
  Consider the trace $\trace = 1$. 
  We have that $\serverB_0
    \wt{\trace} \serverB_1$ and $\client_0 \wt{\co{\trace}} \client_1$.
  Since $\serverB_0 \st[\aa] \serverB_2$ and $\client_0 \st[\co{\aa}]
    \client_2$,
  rule \scom implies that $\csysmp{\serverB_0}{\client_0}
    \st[\tau] \csysmp{\serverB_2}{\client_2}$, then we have that $\lnot \nosync{\serverB_0}{\client_0}{\delay}$ for every $\delay \in \Rg$,
  thus the rule \sdelayMP cannot be applied for any $\delay \in \Rg$
  and neither can rules \stauserver and \stauclient.
  Therefore, the entire \TLTS of the parallel composition
  $\csysmp{\serverB_0}{\client_0}$ is
  $
    \csysmp{\serverB_0}{\client_0} \st[\tau] \csysmp{\serverB_2}{\client_2}
  $
  and, crucially, we have the required
  $\csysmp{\serverB_0}{\client_0} \Nwt{\delay}  \csysmp{\serverB_1}{\client_1}$ for every $\delay \in \Rg$.
  \hfill\qed
\end{example}

The reason why \Cref{lem:zipping} does not hold for $\csysmp{-}{-}$
is the same which lets us prove in the next example that
trace inclusion is not sound for~$\mayfleqmp[\genlts]$.

\begin{example}
  \label{ex:traceleq-not-sound}
  Recall the \TLTS of $q_0$ and $r_0$ discussed in \Cref{counter-zipping},
  and consider the following \TLTS,
  (where the transitions due to \timeAx 
  are omitted):
  \begin{center}
    \begin{tikzcd}
      \server_0 \arrow[r, "1"]
      & \server_1
    \end{tikzcd}
  \end{center}
  The \TLTS of $\server_0$ satisfies the \mp axiom.
  Since the \TLTS of $\server_0$ is a subgraph of
  the \TLTS of $\serverB_0$, we deduce
  that $\server_0 \traceleq \serverB_0$.
  Suppose that $\client_1$ is the only {\em bad} state in the client.

  In \Cref{counter-zipping} we have already proven that
  $\csysmp{\serverB_0}{\client_0} \st[\tau] \csysmp{\serverB_2}{\client_2}$
  is the only computation of $\csysmp{\serverB_0}{\client_0}$.
  Since in this computation the client does not reach its only bad state,
  namely $r_1$, we have that $\Nmayfmp{\serverB_0}{\client_0}$.
  In contrast, we have that
  $$ \inferrule*[right=\sdelayMP]
    {\server_0 \st[ 1 ] \server_1 \\ \client_0 \st[ 1 ] \client_1 \\
      \nosync{\server_0}{\client_0}{1}}
    {\csysmp{\server_0}{\client_0} \st[ 1 ] \csysmp{\server_1}{\client_1}}
  $$
  which proves that $\MayFmp{\server_0}{\client_0}$.
  This shows that using the semantics of parallel composition that preserves
  \mp, we have ${\traceleq} \not\subseteq {\mayfleqmp[\set{r_0}]}$ (\Cref{eq:trace-inclusion-not-sound}).
  \hfill\qed
\end{example}

Recall now Timed \CCS \cite{DBLP:conf/icalp/Yi91,reactive-systems}
and the theory of testing developed for it in \cite{testingtimedCCS}.
Theorem 1 of {\em op. cit.} states that the \maypreorder coincides
with language inclusion. We give a counter example this this statement.

\begin{example}
  \label{ex:counter-example-char-may}
  Let $p_0 = nil$, $q_0=a.nil$ and $r_0 = a.nil \triangleleft_1 \omega.nil$ in Timed \CCS.
  Their \TLTS are as follows
  (where the transitions due to \timeAx and persistency are omitted for readability):
  \begin{center}
    \begin{tikzcd}
      p_0 \arrow[loop right, "1"]
    \end{tikzcd}
    \qquad
    \begin{tikzcd}[column sep=small]
      q_0 \arrow[loop right, "1"] \arrow[d, "a"]
      \\
      nil \arrow[loop right, "1"]
    \end{tikzcd}
    \qquad
    \begin{tikzcd}
      r_0 \arrow[r, "1"] \arrow[dr, "a"]
      & a.nil \triangleleft_0 \omega.nil \arrow[r, "\tau"] \arrow[d, "a"]
      & \omega.nil \arrow[dl, "\omega"]
      \\
      & nil  \arrow[loop right, "1"]
    \end{tikzcd}
  \end{center}
  Then the only {\em bad} state is $\omega.nil$ and exactly the same reasoning as
  in \Cref{ex:traceleq-not-sound} applies.
  \hfill\qed
\end{example}
\noindent
We remark that the phenomenon shown
in the three examples above
appears using  synchronous communication, \ie it
does not require using any of the axioms in \fwdAx or \fdbAx.

%% file: rw.tex
\section{Related work}
\label{sec:rw}

{\bfseries Untimed settings with asynchronous communication. }
The \maypreorder has been characterised for asynchronous \CCS (\ACCS),
in \cite{DBLP:conf/fsttcs/CastellaniH98} by comparing traces
with so-called {\em asynchronous} traces.
Asynchronous traces correspond to traces of \LTSs in the class \fwdAx
(\ie with forwarding), and our \Cref{th:t-alt-charac-may-fwd}
can be seen as a generalisation to \TLTS of their result.
Another characterisation for \ACCS is given
in \cite{DBLP:journals/iandc/BorealeNP02} which relies
on a preorder on traces (see Table 2 {\em op. cit.}).
Our \Cref{lem:t-delay}
adapts to \TLTS statements given in~\cite[Lemmas 6.10, 6.11, 6.14]{toplas}.
These morphisms on finite words can be traced back to the
preorder on traces of~\cite{DBLP:journals/iandc/BorealeNP02}.
To the best of our knowledge, the most recent characterisation
of the \maypreorder for an asynchronous setting is the
one presented in \cite{DBLP:conf/birthday/BaldanBGV15}. %
It relies on a saturated \LTS where the transitions added to perform
the saturation are exactly those that in \fwdAx are due to the axiom \boom.

{\bfseries Timed settings with synchronous communication. }
The authors of~\cite{timedcsp03} study an augmented version of Timed CSP~\cite{Schneider2000} where
delays in syntactic terms are restricted to integer values. %
They show that some widely used real-time properties, %
such as safe reachability, constant availability, or
bounded response, can be captured as Timed CSP refinement. %
The notion of ``correct implementation'' with respect to a specification
is defined by trace inclusion (for three safety properties: reachability, bounded invariance and bounded response)
and refusal trace inclusion (for two liveness properties: constant
availability and timestop-freedom). Moreover, their Theorem 4 shows
that using discrete time suffices for their purposes.
Related, 
several timed semantics have been considered for Timed CSP~\cite{Ouaknine2000,Schneider2000},
including early works of Reed and Roscoe~\cite{ReedR88} and Davies~\cite{Davies1993}. 
Schneider's treatment~\cite{Schneider2000}, includes a (continuous) timed
failures model (TF), and a finite version (TFT), where~\cite[p. 364]{Schneider2000} it is observed (without proof) 
that may testing corresponds to refinement in TFT and must testing to refinement in TF.
Moreover in \cite[Ch. 13]{Schneider2000}, several (timewise) refinement relations are studied 
between continuous Timed CSP and untimed and discrete models, enabling, for example, the 
reuse of CSP's refinement-checker FDR~\cite{Gibson-RobinsonABR14}, including by mapping to a theory with a special 
event $tock$~\cite{Roscoe10}, much like the role of $\sigma$ in~\cite{DBLP:journals/iandc/HennessyR95} 
and similarly as seen in other process calculi~\cite{Groote90,MollerT90,NicollinS94}, denoting the passage of discrete time. 
In the $tock$-CSP setting~\cite{BaxterRC22}, refinement captures both safety and liveness over time.

In \cite{bruda2010testing}, the authors characterise the \textsc{may}-preorder
by trace inclusion for real-time systems modelled as timed transition systems.
In their setting, tests specify timing constraints on the discreet actions
via resettable clocks, and infinite executions are handled using a Büchi-like
notion of trace. Moreover, their labels combine delays and actions into pairs, whereas we treat delays and actions independently.
The difference between our work is that we have shown that axioms
for asynchronous communication and for times can be used together.
Program communication in \cite{bruda2010testing} instead is synchronous.
Moreover our arguments rely on axioms which, for completeness, we
had to find, while the authors of \cite{bruda2010testing} work on
concrete Büchi-automata.


The authors of \cite{DBLP:journals/iandc/HennessyR95} characterise
the \mustpreorder via an alternative preorder that differs from
the standard ones based on acceptance sets or must sets.
Their characterisation is developed for a process algebra
with discrete time (\ie the passage of time is represented by
an action $\sigma$), and it accounts for \mp.

%% file: conclusion.tex
\section{Conclusion}
\label{sec:conclusion}

A classical result by Alpern and
Schneider~\cite{DBLP:journals/ipl/AlpernS85,DBLP:journals/dc/AlpernS87}
is that every property of a program is a conjunction of a safety one
and of a liveness one.
To ensure that software updates do not cause any regression, we thus
need techniques to preserve these two kinds of properties, and in
concurrency theory the~$\opMay$ and~$\opMust$ preorders do exactly
this.
In this paper we have proven that in a setting where programs are timed
and communicate via a shared medium, \ie asynchronously,
the \maypreorder is characterised by the inclusion of timed weak traces
(\Cref{th:t-alt-charac-may-fwd}).
Since we work axiomatically, the proof of completeness required
conceiving the novel axioms for tests given in \Cref{tab:prop-tt}.
Moreover, we have proposed a non-standard definition
of weak timed trace that will help us add the presented
proofs to our existing Rocq development~\cite{artifact}.
Perhaps more importantly, in \Cref{sec:mp} we have shown that if
we use the semantics of parallel composition that is compatible with the
\mp axiom, then both the soundness of trace inclusion \wrt \maypreorder,
and the standard zipping result (\Cref{lem:zipping}) are false.
Since the authors of~\cite{testingtimedCCS} work in a setting
where \mp holds (\cite[Lemma 2.4]{testingtimedCCS}),
the counterexamples presented in  \Cref{sec:mp} suggest that
Theorem 1 and Theorem 2 of~\cite{testingtimedCCS}
warrant a novel careful analysis.

Theorem 3.4 of~\cite{DBLP:journals/iandc/HennessyR95} is a starting point
to develop a testing theory for \TLTS in presence of \mp and continuous
time. Moreover adapting it to asynchronous communication will be a test
for the approach advocated in~\cite{DBLP:conf/esop/BernardiCLS25},
\ie just use forwarding. The test axioms in \Cref{tab:prop-tt}
provide a basis for deriving the axioms in this setting.

The standard characterisations of the \mustpreorder depend on
the notion of weak trace. We claim that \Cref{th:t-alt-charac-may-fwd}
gives the right notion for the setting discussed in this paper,
and we are already using it to pursue the study of the~\mustpreorder.
Whether the notion of barb used in~\cite{DBLP:journals/iandc/HennessyR95}
can be adapted to work with our weak timed traces remains to be seen.

An orthogonal issue is whether real numbers are actually necessary
to characterise testing preorders for calculi with timeouts.
For instance, the authors of~\cite{DBLP:journals/lmcs/BrengosP19}
require time delays merely to carry a monoid structure.
This may be sufficient to formulate our proofs,
and we plan to investigate this matter using
(axioms capturing the semantics of) both timed \CCS and timed \CSP.

The rich literature on {\bfseries ioco}-testing may provide
techniques to reason on contextual preorders in timed settings.
For instance both \cite[Definition 5]{DBLP:conf/formats/SchmaltzT08}
and the definition of the relation {\em tioco} in
\cite{DBLP:journals/tocl/BaxterCGH23}
are reminiscent of the preorder~$\preccurlyeq_M$ given in \cite[Section
4]{DBLP:conf/esop/BernardiCLS25}.
We leave a careful comparison with the literature on {\bfseries ioco} as
future work.

Given the connections between~$\opMay$ and~$\opMust$ preorders,
and the (extensional) equality of the \mustpreorder with
failure divergence refinement (\cite[Corollary 3]{DBLP:conf/esop/BernardiCLS25}),
we hope that this submission will spur collaboration within the process calculi
community to work on joint results on timed CSP, mechanisations, and tools.

%% file: main.bbl
\begin{thebibliography}{10}
\providecommand{\bibitemdeclare}[2]{}
\providecommand{\surnamestart}{}
\providecommand{\surnameend}{}
\providecommand{\urlprefix}{Available at }
\providecommand{\url}[1]{\texttt{#1}}
\providecommand{\href}[2]{\texttt{#2}}
\providecommand{\urlalt}[2]{\href{#1}{#2}}
\providecommand{\doi}[1]{doi:\urlalt{https://doi.org/#1}{#1}}
\providecommand{\eprint}[1]{arXiv:\urlalt{https://arxiv.org/abs/#1}{#1}}
\providecommand{\bibinfo}[2]{#2}

\bibitemdeclare{book}{reactive-systems}
\bibitem{reactive-systems}
\bibinfo{author}{Luca \surnamestart Aceto\surnameend}, \bibinfo{author}{Anna
  \surnamestart Ing\'{o}lfsd\'{o}ttir\surnameend},
  \bibinfo{author}{Kim~Guldstrand \surnamestart Larsen\surnameend} \&
  \bibinfo{author}{Jiri \surnamestart Srba\surnameend} (\bibinfo{year}{2007}):
  \emph{\bibinfo{title}{Reactive Systems: Modelling, Specification and
  Verification}}.
\newblock \bibinfo{publisher}{Cambridge University Press},
  \doi{10.1017/CBO9780511814105}.

\bibitemdeclare{article}{DBLP:journals/ipl/AlpernS85}
\bibitem{DBLP:journals/ipl/AlpernS85}
\bibinfo{author}{Bowen \surnamestart Alpern\surnameend} \&
  \bibinfo{author}{Fred~B. \surnamestart Schneider\surnameend}
  (\bibinfo{year}{1985}): \emph{\bibinfo{title}{Defining Liveness}}.
\newblock {\slshape \bibinfo{journal}{Inf. Process. Lett.}},
  \doi{10.1016/0020-0190(85)90056-0}.

\bibitemdeclare{article}{DBLP:journals/dc/AlpernS87}
\bibitem{DBLP:journals/dc/AlpernS87}
\bibinfo{author}{Bowen \surnamestart Alpern\surnameend} \&
  \bibinfo{author}{Fred~B. \surnamestart Schneider\surnameend}
  (\bibinfo{year}{1987}): \emph{\bibinfo{title}{Recognizing Safety and
  Liveness}}.
\newblock {\slshape \bibinfo{journal}{Distributed Comput.}},
  \doi{10.1007/BF01782772}.

\bibitemdeclare{book}{DBLP:books/ws/AmadioB27}
\bibitem{DBLP:books/ws/AmadioB27}
\bibinfo{author}{Roberto~M. \surnamestart Amadio\surnameend} \&
  \bibinfo{author}{Giovanni \surnamestart Bernardi\surnameend}
  (\bibinfo{year}{2027}): \emph{\bibinfo{title}{Operational Methods in
  Semantics}}.
\newblock \bibinfo{publisher}{WorldScientific}, \doi{10.1142/14882}.

\bibitemdeclare{inproceedings}{DBLP:conf/birthday/BaldanBGV15}
\bibitem{DBLP:conf/birthday/BaldanBGV15}
\bibinfo{author}{Paolo \surnamestart Baldan\surnameend},
  \bibinfo{author}{Filippo \surnamestart Bonchi\surnameend},
  \bibinfo{author}{Fabio \surnamestart Gadducci\surnameend} \&
  \bibinfo{author}{Giacoma~Valentina \surnamestart Monreale\surnameend}
  (\bibinfo{year}{2015}): \emph{\bibinfo{title}{{Asynchronous Traces and Open
  Petri Nets}}}.
\newblock In: {\slshape \bibinfo{booktitle}{Programming Languages with
  Applications to Biology and Security - Essays Dedicated to Pierpaolo Degano
  on the Occasion of His 65th Birthday}}, \doi{10.1007/978-3-319-25527-9_8}.

\bibitemdeclare{article}{DBLP:journals/tocl/BaxterCGH23}
\bibitem{DBLP:journals/tocl/BaxterCGH23}
\bibinfo{author}{James \surnamestart Baxter\surnameend}, \bibinfo{author}{Ana
  \surnamestart Cavalcanti\surnameend}, \bibinfo{author}{Maciej \surnamestart
  Gazda\surnameend} \& \bibinfo{author}{Robert~M. \surnamestart
  Hierons\surnameend} (\bibinfo{year}{2023}): \emph{\bibinfo{title}{Testing
  using {CSP} Models: Time, Inputs, and Outputs}}.
\newblock {\slshape \bibinfo{journal}{{ACM} Trans. Comput. Log.}},
  \doi{10.1145/3572837}.

\bibitemdeclare{article}{BaxterRC22}
\bibitem{BaxterRC22}
\bibinfo{author}{James \surnamestart Baxter\surnameend}, \bibinfo{author}{Pedro
  \surnamestart Ribeiro\surnameend} \& \bibinfo{author}{Ana \surnamestart
  Cavalcanti\surnameend} (\bibinfo{year}{2022}): \emph{\bibinfo{title}{Sound
  reasoning in tock-CSP}}.
\newblock {\slshape \bibinfo{journal}{Acta Informatica}},
  \doi{10.1007/s00236-020-00394-3}.

\bibitemdeclare{article}{toplas}
\bibitem{toplas}
\bibinfo{author}{Giovanni \surnamestart Bernardi\surnameend},
  \bibinfo{author}{Ilaria \surnamestart Castellani\surnameend},
  \bibinfo{author}{Paul \surnamestart Laforgue\surnameend},
  \bibinfo{author}{Vincent \surnamestart Padovani\surnameend} \&
  \bibinfo{author}{L{\'{e}}o \surnamestart Stefanesco\surnameend}
  (\bibinfo{year}{2026}): \emph{\bibinfo{title}{Constructive characterisations
  of the MUST-preorder for asynchrony}}.
\newblock {\slshape \bibinfo{journal}{TOPLAS}}, \doi{10.1145/3842749}.

\bibitemdeclare{inproceedings}{DBLP:conf/esop/BernardiCLS25}
\bibitem{DBLP:conf/esop/BernardiCLS25}
\bibinfo{author}{Giovanni \surnamestart Bernardi\surnameend},
  \bibinfo{author}{Ilaria \surnamestart Castellani\surnameend},
  \bibinfo{author}{Paul \surnamestart Laforgue\surnameend} \&
  \bibinfo{author}{L{\'{e}}o \surnamestart Stefanesco\surnameend}
  (\bibinfo{year}{2025}): \emph{\bibinfo{title}{Constructive characterisations
  of the MUST-preorder for asynchrony}}.
\newblock In: {\slshape \bibinfo{booktitle}{ESOP}},
  \doi{10.1007/978-3-031-91118-7_4}.

\bibitemdeclare{}{artifact}
\bibitem{artifact}
\bibinfo{author}{Giovanni \surnamestart Bernardi\surnameend},
  \bibinfo{author}{Ilaria \surnamestart Castellani\surnameend},
  \bibinfo{author}{Paul \surnamestart Laforgue\surnameend} \&
  \bibinfo{author}{Leo \surnamestart Stefanesco\surnameend}
  (\bibinfo{year}{2025}): \emph{\bibinfo{title}{Formal proofs for Constructive
  characterisations of the MUST-preorder for asynchrony}}.
\newblock \urlprefix\url{https://zenodo.org/records/14735088}.

\bibitemdeclare{unpublished}{bernardi:hal-05602369}
\bibitem{bernardi:hal-05602369}
\bibinfo{author}{Giovanni \surnamestart Bernardi\surnameend},
  \bibinfo{author}{Hugo \surnamestart F{\'e}r{\'e}e\surnameend} \&
  \bibinfo{author}{Ga{\"e}tan \surnamestart Lopez\surnameend}
  (\bibinfo{year}{2026}): \emph{\bibinfo{title}{{A uniform characterisation of
  the (a)synchronous must-preorder}}}.
\newblock \eprint{2605.02362}.

\bibitemdeclare{article}{DBLP:journals/iandc/BorealeNP02}
\bibitem{DBLP:journals/iandc/BorealeNP02}
\bibinfo{author}{Michele \surnamestart Boreale\surnameend},
  \bibinfo{author}{Rocco~De \surnamestart Nicola\surnameend} \&
  \bibinfo{author}{Rosario \surnamestart Pugliese\surnameend}
  (\bibinfo{year}{2002}): \emph{\bibinfo{title}{{Trace and Testing Equivalence
  on Asynchronous Processes}}}.
\newblock {\slshape \bibinfo{journal}{Inf. Comput.}},
  \doi{10.1006/inco.2001.3080}.

\bibitemdeclare{article}{DBLP:journals/lmcs/BrengosP19}
\bibitem{DBLP:journals/lmcs/BrengosP19}
\bibinfo{author}{Tomasz \surnamestart Brengos\surnameend} \&
  \bibinfo{author}{Marco \surnamestart Peressotti\surnameend}
  (\bibinfo{year}{2019}): \emph{\bibinfo{title}{Behavioural equivalences for
  timed systems}}.
\newblock {\slshape \bibinfo{journal}{Log. Methods Comput. Sci.}},
  \doi{10.23638/LMCS-15(1:17)2019}.

\bibitemdeclare{article}{DBLP:journals/iandc/Brookes96}
\bibitem{DBLP:journals/iandc/Brookes96}
\bibinfo{author}{Stephen~D. \surnamestart Brookes\surnameend}
  (\bibinfo{year}{1996}): \emph{\bibinfo{title}{Full Abstraction for a
  Shared-Variable Parallel Language}}.
\newblock {\slshape \bibinfo{journal}{Inf. Comput.}},
  \doi{10.1006/inco.1996.0056}.

\bibitemdeclare{article}{DBLP:journals/jacm/BrookesHR84}
\bibitem{DBLP:journals/jacm/BrookesHR84}
\bibinfo{author}{Stephen~D. \surnamestart Brookes\surnameend},
  \bibinfo{author}{C.~A.~R. \surnamestart Hoare\surnameend} \&
  \bibinfo{author}{A.~W. \surnamestart Roscoe\surnameend}
  (\bibinfo{year}{1984}): \emph{\bibinfo{title}{{A Theory of Communicating
  Sequential Processes}}}.
\newblock {\slshape \bibinfo{journal}{J. {ACM}}}, \doi{10.1145/828.833}.

\bibitemdeclare{article}{bruda2010testing}
\bibitem{bruda2010testing}
\bibinfo{author}{Stefan~D \surnamestart Bruda\surnameend} \&
  \bibinfo{author}{Chun \surnamestart Dai\surnameend} (\bibinfo{year}{2010}):
  \emph{\bibinfo{title}{A testing theory for real-time systems}}.
\newblock {\slshape \bibinfo{journal}{Int. Journal of Computers}}.
\newblock \urlprefix\url{https://www.naun.org/main/NAUN/computers/19-329.pdf}.

\bibitemdeclare{inproceedings}{DBLP:conf/fsttcs/CastellaniH98}
\bibitem{DBLP:conf/fsttcs/CastellaniH98}
\bibinfo{author}{Ilaria \surnamestart Castellani\surnameend} \&
  \bibinfo{author}{Matthew \surnamestart Hennessy\surnameend}
  (\bibinfo{year}{1998}): \emph{\bibinfo{title}{{Testing Theories for
  Asynchronous Languages}}}.
\newblock In: {\slshape \bibinfo{booktitle}{FSTTCS}},
  \doi{10.1007/978-3-540-49382-2_9}.

\bibitemdeclare{book}{Davies1993}
\bibitem{Davies1993}
\bibinfo{author}{Jim \surnamestart Davies\surnameend} (\bibinfo{year}{1993}):
  \emph{\bibinfo{title}{Specification and proof in real-time {CSP}}}.
\newblock \bibinfo{series}{Distinguished dissertations in computer science},
  \bibinfo{publisher}{Cambridge University Press},
  \doi{10.1017/CBO9780511569760}.

\bibitemdeclare{article}{DBLP:journals/tcs/NicolaH84}
\bibitem{DBLP:journals/tcs/NicolaH84}
\bibinfo{author}{Rocco \surnamestart {De~Nicola}\surnameend} \&
  \bibinfo{author}{Matthew \surnamestart Hennessy\surnameend}
  (\bibinfo{year}{1984}): \emph{\bibinfo{title}{{Testing Equivalences for
  Processes}}}.
\newblock {\slshape \bibinfo{journal}{Theor. Comput. Sci.}},
  \doi{10.1016/0304-3975(84)90113-0}.

\bibitemdeclare{book}{DBLP:series/txtcs/Fokkink07}
\bibitem{DBLP:series/txtcs/Fokkink07}
\bibinfo{author}{Wan~J. \surnamestart Fokkink\surnameend}
  (\bibinfo{year}{2007}): \emph{\bibinfo{title}{Modelling Distributed
  Systems}}.
\newblock \bibinfo{publisher}{Springer}, \doi{10.1007/978-3-540-73938-8}.

\bibitemdeclare{inproceedings}{Gibson-RobinsonABR14}
\bibitem{Gibson-RobinsonABR14}
\bibinfo{author}{Thomas \surnamestart Gibson{-}Robinson\surnameend},
  \bibinfo{author}{Philip~J. \surnamestart Armstrong\surnameend},
  \bibinfo{author}{Alexandre \surnamestart Boulgakov\surnameend} \&
  \bibinfo{author}{A.~W. \surnamestart Roscoe\surnameend}
  (\bibinfo{year}{2014}): \emph{\bibinfo{title}{{FDR3} - {A} Modern Refinement
  Checker for {CSP}}}.
\newblock In: {\slshape \bibinfo{booktitle}{TACAS}},
  \doi{10.1007/978-3-642-54862-8_13}.

\bibitemdeclare{inproceedings}{DBLP:conf/ifipTCS/Glabbeek10}
\bibitem{DBLP:conf/ifipTCS/Glabbeek10}
\bibinfo{author}{Rob~J. \surnamestart van Glabbeek\surnameend}
  (\bibinfo{year}{2010}): \emph{\bibinfo{title}{The Coarsest Precongruences
  Respecting Safety and Liveness Properties}}.
\newblock In: {\slshape \bibinfo{booktitle}{TCS}},
  \doi{10.1007/978-3-642-15240-5_3}.

\bibitemdeclare{inproceedings}{Groote90}
\bibitem{Groote90}
\bibinfo{author}{Jan~Friso \surnamestart Groote\surnameend}
  (\bibinfo{year}{1990}): \emph{\bibinfo{title}{Specification and verification
  of real time systems in {ACP}}}.
\newblock In: {\slshape \bibinfo{booktitle}{{IFIP} {WG6.1} Tenth International
  Symposium on Protocol Specification, Testing and Verification}}.

\bibitemdeclare{article}{DBLP:journals/iandc/HennessyR95}
\bibitem{DBLP:journals/iandc/HennessyR95}
\bibinfo{author}{M.~\surnamestart Hennessy\surnameend} \&
  \bibinfo{author}{T.~\surnamestart Regan\surnameend} (\bibinfo{year}{1995}):
  \emph{\bibinfo{title}{Process Algebra for Timed Systems}}.
\newblock {\slshape \bibinfo{journal}{Inf. Comput.}},
  \doi{10.1006/inco.1995.1041}.

\bibitemdeclare{inproceedings}{DBLP:conf/programm/Hennessy82}
\bibitem{DBLP:conf/programm/Hennessy82}
\bibinfo{author}{Matthew \surnamestart Hennessy\surnameend}
  (\bibinfo{year}{1982}): \emph{\bibinfo{title}{Powerdomains and
  nondeterministic recursive definitions}}.
\newblock In: {\slshape \bibinfo{booktitle}{International Symposium on
  Programming}}, \doi{10.1007/3-540-11494-7_13}.

\bibitemdeclare{book}{DBLP:books/daglib/0066919}
\bibitem{DBLP:books/daglib/0066919}
\bibinfo{author}{Matthew \surnamestart Hennessy\surnameend}
  (\bibinfo{year}{1988}): \emph{\bibinfo{title}{Algebraic theory of
  processes}}.
\newblock \bibinfo{publisher}{{MIT} Press}.

\bibitemdeclare{book}{DBLP:books/daglib/0018113}
\bibitem{DBLP:books/daglib/0018113}
\bibinfo{author}{Matthew \surnamestart Hennessy\surnameend}
  (\bibinfo{year}{2007}): \emph{\bibinfo{title}{{A distributed Pi-calculus}}}.
\newblock \bibinfo{publisher}{Cambridge University Press},
  \doi{10.1017/CBO9780511611063}.

\bibitemdeclare{inproceedings}{DBLP:conf/mfcs/HennessyP79}
\bibitem{DBLP:conf/mfcs/HennessyP79}
\bibinfo{author}{Matthew \surnamestart Hennessy\surnameend} \&
  \bibinfo{author}{Gordon~D. \surnamestart Plotkin\surnameend}
  (\bibinfo{year}{1979}): \emph{\bibinfo{title}{Full Abstraction for a Simple
  Parallel Programming Language}}.
\newblock In: {\slshape \bibinfo{booktitle}{MFCS}},
  \doi{10.1007/3-540-09526-8_8}.

\bibitemdeclare{inproceedings}{DBLP:conf/ecoop/HondaT91}
\bibitem{DBLP:conf/ecoop/HondaT91}
\bibinfo{author}{Kohei \surnamestart Honda\surnameend} \&
  \bibinfo{author}{Mario \surnamestart Tokoro\surnameend}
  (\bibinfo{year}{1991}): \emph{\bibinfo{title}{{An Object Calculus for
  Asynchronous Communication}}}.
\newblock In: {\slshape \bibinfo{booktitle}{ECOOP}}, \doi{10.1007/BFb0057019}.

\bibitemdeclare{article}{DBLP:journals/tcs/JeffreyR05}
\bibitem{DBLP:journals/tcs/JeffreyR05}
\bibinfo{author}{Alan \surnamestart Jeffrey\surnameend} \&
  \bibinfo{author}{Julian \surnamestart Rathke\surnameend}
  (\bibinfo{year}{2005}): \emph{\bibinfo{title}{A fully abstract may testing
  semantics for concurrent objects}}.
\newblock {\slshape \bibinfo{journal}{Theor. Comput. Sci.}},
  \doi{10.1016/j.tcs.2004.10.012}.

\bibitemdeclare{article}{DBLP:journals/iandc/KanellakisS90}
\bibitem{DBLP:journals/iandc/KanellakisS90}
\bibinfo{author}{Paris~C. \surnamestart Kanellakis\surnameend} \&
  \bibinfo{author}{Scott~A. \surnamestart Smolka\surnameend}
  (\bibinfo{year}{1990}): \emph{\bibinfo{title}{{CCS} Expressions, Finite State
  Processes, and Three Problems of Equivalence}}.
\newblock {\slshape \bibinfo{journal}{Inf. Comput.}},
  \doi{10.1016/0890-5401(90)90025-D}.

\bibitemdeclare{inproceedings}{DBLP:conf/esop/KoutavasH11}
\bibitem{DBLP:conf/esop/KoutavasH11}
\bibinfo{author}{Vasileios \surnamestart Koutavas\surnameend} \&
  \bibinfo{author}{Matthew \surnamestart Hennessy\surnameend}
  (\bibinfo{year}{2011}): \emph{\bibinfo{title}{{A Testing Theory for a
  Higher-Order Cryptographic Language - (Extended Abstract)}}}.
\newblock In: {\slshape \bibinfo{booktitle}{ESOP}},
  \doi{10.1007/978-3-642-19718-5_19}.

\bibitemdeclare{article}{10.1145/3788687}
\bibitem{10.1145/3788687}
\bibinfo{author}{Nancy~A \surnamestart Lynch\surnameend} \&
  \bibinfo{author}{Mark~R \surnamestart Tuttle\surnameend}
  (\bibinfo{year}{2026}): \emph{\bibinfo{title}{An Introduction to Input/Output
  Automata}}.
\newblock {\slshape \bibinfo{journal}{Form. Asp. Comput.}},
  \doi{10.1145/3788687}.

\bibitemdeclare{inproceedings}{MollerT90}
\bibitem{MollerT90}
\bibinfo{author}{Faron \surnamestart Moller\surnameend} \&
  \bibinfo{author}{Chris M.~N. \surnamestart Tofts\surnameend}
  (\bibinfo{year}{1990}): \emph{\bibinfo{title}{A Temporal Calculus of
  Communicating Systems}}.
\newblock In: {\slshape \bibinfo{booktitle}{CONCUR}}, \doi{10.1007/BFb0039073}.

\bibitemdeclare{phdthesis}{morrisphd}
\bibitem{morrisphd}
\bibinfo{author}{James~H. \surnamestart Morris\surnameend}
  (\bibinfo{year}{1969}): \emph{\bibinfo{title}{Lambda-calculus models of
  programming languages}}.
\newblock Ph.D. thesis.
\newblock \urlprefix\url{http://hdl.handle.net/1721.1/64850}.

\bibitemdeclare{article}{NicollinS94}
\bibitem{NicollinS94}
\bibinfo{author}{Xavier \surnamestart Nicollin\surnameend} \&
  \bibinfo{author}{Joseph \surnamestart Sifakis\surnameend}
  (\bibinfo{year}{1994}): \emph{\bibinfo{title}{The Algebra of Timed Processes,
  {ATP:} Theory and Application}}.
\newblock {\slshape \bibinfo{journal}{Inf. Comput.}},
  \doi{10.1006/inco.1994.1083}.

\bibitemdeclare{book}{PPA}
\bibitem{PPA}
\bibinfo{author}{F.~\surnamestart Nielson\surnameend}, \bibinfo{author}{H.~Riis
  \surnamestart Nielson\surnameend} \& \bibinfo{author}{C.~L. \surnamestart
  Hankin\surnameend} (\bibinfo{year}{1999}): \emph{\bibinfo{title}{Principles
  of Program Analysis}}.
\newblock \bibinfo{publisher}{Springer}, \doi{10.1007/978-3-662-03811-6}.

\bibitemdeclare{phdthesis}{Ouaknine2000}
\bibitem{Ouaknine2000}
\bibinfo{author}{Joel \surnamestart Ouaknine\surnameend}
  (\bibinfo{year}{2000}): \emph{\bibinfo{title}{Discrete analysis of continuous
  behaviour in real-time concurrent systems}}.
\newblock Ph.D. thesis, \bibinfo{school}{University of Oxford UK}.
\newblock
  \urlprefix\url{https://people.mpi-sws.org/~joel/publications/thesis.pdf}.

\bibitemdeclare{article}{timedcsp03}
\bibitem{timedcsp03}
\bibinfo{author}{Jo\"{e}l \surnamestart Ouaknine\surnameend} \&
  \bibinfo{author}{James \surnamestart Worrell\surnameend}
  (\bibinfo{year}{2003}): \emph{\bibinfo{title}{Timed CSP = closed timed
  $\epsilon$-automata}}.
\newblock {\slshape \bibinfo{journal}{Nordic J. of Computing}}.
\newblock
  \urlprefix\url{https://people.mpi-sws.org/~joel/publications/timedcsp03.pdf}.

\bibitemdeclare{article}{ReedR88}
\bibitem{ReedR88}
\bibinfo{author}{George~M. \surnamestart Reed\surnameend} \&
  \bibinfo{author}{A.~W. \surnamestart Roscoe\surnameend}
  (\bibinfo{year}{1988}): \emph{\bibinfo{title}{A Timed Model for Communicating
  Sequential Processes}}.
\newblock {\slshape \bibinfo{journal}{Theor. Comput. Sci.}},
  \doi{10.1016/0304-3975(88)90030-8}.

\bibitemdeclare{book}{rival:hal-02402597}
\bibitem{rival:hal-02402597}
\bibinfo{author}{Xavier \surnamestart Rival\surnameend} \&
  \bibinfo{author}{Kwangkeun \surnamestart Yi\surnameend}
  (\bibinfo{year}{2020}): \emph{\bibinfo{title}{{Introduction to Static
  Analysis}}}.
\newblock \bibinfo{publisher}{{MIT Press}}.

\bibitemdeclare{book}{550448}
\bibitem{550448}
\bibinfo{author}{A.~W. \surnamestart Roscoe\surnameend} (\bibinfo{year}{1997}):
  \emph{\bibinfo{title}{The Theory and Practice of Concurrency}}.
\newblock \bibinfo{publisher}{Prentice Hall}.

\bibitemdeclare{book}{Roscoe10}
\bibitem{Roscoe10}
\bibinfo{author}{A.~W. \surnamestart Roscoe\surnameend} (\bibinfo{year}{2010}):
  \emph{\bibinfo{title}{Understanding Concurrent Systems}}.
\newblock \bibinfo{series}{Texts in Computer Science},
  \bibinfo{publisher}{Springer}, \doi{10.1007/978-1-84882-258-0}.

\bibitemdeclare{book}{DBLP:books/daglib/0004377}
\bibitem{DBLP:books/daglib/0004377}
\bibinfo{author}{Davide \surnamestart Sangiorgi\surnameend} \&
  \bibinfo{author}{David \surnamestart Walker\surnameend}
  (\bibinfo{year}{2001}): \emph{\bibinfo{title}{{The Pi-Calculus - a Theory of
  Mobile Processes}}}.
\newblock \bibinfo{publisher}{Cambridge University Press},
  \doi{10.1017/9781316134924}.

\bibitemdeclare{inproceedings}{DBLP:conf/formats/SchmaltzT08}
\bibitem{DBLP:conf/formats/SchmaltzT08}
\bibinfo{author}{Julien \surnamestart Schmaltz\surnameend} \&
  \bibinfo{author}{Jan \surnamestart Tretmans\surnameend}
  (\bibinfo{year}{2008}): \emph{\bibinfo{title}{On Conformance Testing for
  Timed Systems}}.
\newblock In: {\slshape \bibinfo{booktitle}{FORMATS}},
  \doi{10.1007/978-3-540-85778-5_18}.

\bibitemdeclare{book}{Schneider2000}
\bibitem{Schneider2000}
\bibinfo{author}{Steve \surnamestart Schneider\surnameend}
  (\bibinfo{year}{2000}): \emph{\bibinfo{title}{Concurrent and Real-time
  Systems: The CSP Approach}}.
\newblock \bibinfo{publisher}{John Wiley \& Sons, Inc.}

\bibitemdeclare{inproceedings}{DBLP:conf/concur/Selinger97}
\bibitem{DBLP:conf/concur/Selinger97}
\bibinfo{author}{Peter \surnamestart Selinger\surnameend}
  (\bibinfo{year}{1997}): \emph{\bibinfo{title}{{First-Order Axioms for
  Asynchrony}}}.
\newblock In: {\slshape \bibinfo{booktitle}{CONCUR}},
  \bibinfo{publisher}{Springer}, \doi{10.1007/3-540-63141-0_26}.

\bibitemdeclare{inproceedings}{DBLP:conf/icalp/Yi91}
\bibitem{DBLP:conf/icalp/Yi91}
\bibinfo{author}{Wang \surnamestart Yi\surnameend} (\bibinfo{year}{1991}):
  \emph{\bibinfo{title}{{CCS} + Time = An Interleaving Model for Real Time
  Systems}}.
\newblock In: {\slshape \bibinfo{booktitle}{ICALP}},
  \doi{10.1007/3-540-54233-7_136}.

\bibitemdeclare{article}{testingtimedCCS}
\bibitem{testingtimedCCS}
\bibinfo{author}{Shoji \surnamestart Yuen\surnameend}, \bibinfo{author}{Toshiki
  \surnamestart Sakabe\surnameend} \& \bibinfo{author}{Yasuyoshi \surnamestart
  Inagaki\surnameend} (\bibinfo{year}{1996}): \emph{\bibinfo{title}{Symbolic
  Alternative Characterizations of Testing Preorders for Regular Timed
  Processes}}.
\newblock {\slshape \bibinfo{journal}{RIMS Technical report}}.
\newblock \urlprefix\url{http://hdl.handle.net/2433/61244}.

\end{thebibliography}
